\documentclass[10pt,journal]{IEEEtran}
\usepackage{amsmath,amssymb,amsthm,mathtools,bm}
\usepackage{graphicx,booktabs,array}
\usepackage[caption=false,font=footnotesize]{subfig}
\usepackage{url,needspace}
\usepackage{algpseudocode}
\newcounter{algorithm}

\algrenewcommand{\algorithmicrequire}{\textbf{Input:}}
\algrenewcommand{\algorithmicensure}{\textbf{Output:}}
\algrenewcommand{\alglinenumber}[1]{\scriptsize #1:}
\newenvironment{ieeealgorithm}[1]{%
  \par\addvspace{0.7\baselineskip}%
  \noindent\begin{minipage}{\linewidth}%
  \refstepcounter{algorithm}%
  \small\raggedright\setlength{\parskip}{0pt}%
  \hrule\vspace{0.35em}%
  \textbf{Algorithm \thealgorithm\quad #1}\par
  \vspace{0.35em}\hrule\vspace{0.25em}%
}{%
  \vspace{0.25em}\hrule
  \end{minipage}%
  \par\addvspace{0.7\baselineskip}%
}
\newtheorem{theorem}{Theorem}
\newtheorem{proposition}[theorem]{Proposition}
\newtheorem{corollary}[theorem]{Corollary}

\theoremstyle{remark}

\newcommand{\method}{\mbox{R1-STAR}}
\newcommand{\gmethod}{\mbox{G-R1-STAR}}
\newcommand{\methodname}{Rank-One Structured Array Recovery}
\newcommand{\gmethodname}{Generalized Rank-One Structured Array Recovery}
\AtBeginDocument{\lefthyphenmin=2\righthyphenmin=3}
\allowdisplaybreaks
\usepackage[hidelinks,hypertexnames=false]{hyperref}
\begin{document}
\title{\methodname{} for Joint DOA and Subarray Orientation Estimation in Partly Calibrated Arrays}

\author{Jialang Li,~\IEEEmembership{Student Member,~IEEE,} Lutao Liu,~\IEEEmembership{Senior Member,~IEEE,}  Muran Guo,~\IEEEmembership{Member,~IEEE}

\thanks{Jialang Li, Muran Guo and Lutao Liu are with the College of Information and Communication Engineering, Harbin Engineering University, Harbin 150001, China,  (E-mail: lijialang@hrbeu.edu.cn, Corresponding author: liulutao@hrbeu.edu.cn, guomuran@hrbeu.edu.cn).}}

\begingroup
\maketitle
\endgroup
\begin{abstract}
We consider joint estimation of directions of arrival (DOAs) and subarray orientations in partly calibrated arrays when no single subarray can resolve all the sources. The array consists of synchronized uniform linear subarrays with unknown relative phases. We propose \methodname{} (\method{}) and a covariance-constrained extension, \gmethodname{} (\gmethod{}). Both methods exploit shift invariance and equal response magnitudes to recover steering vectors before jointly fitting the angles. For uncorrelated sources, \gmethod{} further requires that the recovered steering vectors and source powers reproduce the signal covariance matrix. We establish generic local frame identifiability in a physical family of short subarrays beyond the kernel recovery condition. An explicit construction shows that the complete frame can be locally identifiable despite continuous ambiguities under individual-column constraints. We further derive the asymptotic angular covariance of unrefined \gmethod{} under Gaussian sampling and quantify the contribution of empirical source cross-correlations. We also provide initialization of geometry and nuisance parameters and establish local efficiency conditions for covariance-likelihood refinement. Simulations confirm the expanded recovery range and predicted snapshot dependence, with refined estimates close to the corresponding Cram\'er--Rao bounds in many of the scenarios tested.
\end{abstract}
\begin{IEEEkeywords}
Direction-of-arrival estimation, partly calibrated arrays, subarray orientation, steering matrix recovery.
\end{IEEEkeywords}

\section{Introduction}\label{sec:introduction}
In radar, sonar, and wireless sensing, a large aperture helps resolve closely spaced directions of arrival (DOAs)~\cite{krim1996,pesavento2023}. With known array geometry, each candidate DOA specifies a steering vector. Subspace and maximum likelihood methods~\cite{stoica1989,viberg1991}, sparse reconstruction and covariance fitting~\cite{malioutov2005,stoica2011spice}, and gridless methods~\cite{yang2015gridless} exploit this mapping or its spatial structure. When short subarrays form a large aperture, their internal geometries are often better known than their relative positions and orientations~\cite{pesavento2002,see2004,elkader2006}.

In a partly calibrated array (PCA), translations and rotations affect the subarray response differently. For a narrowband far-field source, translation shifts all sensor phases in a subarray equally. Rotation changes the intersensor phase differences. In a uniform linear array (ULA) oriented at $\alpha_j$, the phase progression depends on the local angle $\theta_k-\alpha_j$ for a source with DOA $\theta_k$. For a given source, subtracting the local angles at two subarrays gives their relative orientation. We study joint DOA and orientation estimation when no ULA resolves all sources. Consider four three-sensor ULAs observing eleven uncorrelated sources. Each subarray signal covariance matrix can have rank three, leaving no noise subspace for conventional MUSIC~\cite{schmidt1986}. The eleven steering vectors can nevertheless be linearly independent across the twelve sensors. In this case, the full-array covariance matrix still determines an 11-dimensional signal subspace. The question is whether the known subarray structure and the covariance matrix jointly provide enough information to identify the individual steering vectors despite the unknown subarray orientations.

Array calibration can use reference sources~\cite{ng1996} or proceed jointly with DOA estimation~\cite{weiss1989,weiss1996,liao2012}. Blind calibration exploits covariance structure~\cite{weiss2020,ramamohan2023} or source separation~\cite{liu2017bss}. ESPRIT and related methods exploit shift invariance between identical sensor groups with known relative displacements~\cite{roy1989,swindlehurst1992mi,swindlehurst2001mi}. For unknown displacements and known local manifolds, the rank reduction estimator (RARE) eliminates intersubarray coefficients from the direction search~\cite{pesavento2002,see2004}. Pesavento \emph{et al.}~\cite{pesavento2002unique} derived a condition for uniqueness of the RARE estimates. Other methods exploit block sparsity and low rank~\cite{steffens2018}, estimate intersubarray errors jointly with DOAs~\cite{song2024frare}, or use shift invariance in rectangular arrays~\cite{liu2024pcra}.

For uncorrelated sources, the phase shifts due to translation cancel in each subarray covariance matrix. Noncoherent fusion of these matrices can identify more sources than any single subarray can resolve~\cite{suleiman2018}. Sparse subarrays offer additional spatial lags through their difference coarrays~\cite{leite2024}. The cross-covariance matrices between subarrays retain the relative phases. Previous studies addressed phase offsets common to all sources at each subarray~\cite{tirer2020,tirer2022} and exploited approximate source orthogonality after transforming single-snapshot data~\cite{zhang2023aperture}. We use the full covariance matrix of synchronized subarrays with calibrated gain magnitudes. The unknown intersubarray phases depend on the source and remain constant across snapshots.

Unknown orientations complicate both coherent and noncoherent processing. Robust rank reduction accommodates errors in nominal orientations~\cite{elkader2006}. Song \emph{et al.}~\cite{song2026} used the reference subarray's noise subspace to mitigate orientation errors in noncoherent processing. This subspace can have dimension zero in the eleven-source example. Su \emph{et al.}~\cite{su2025} proposed block-structured steering matrix recovery (BSSMR) to handle displacement, gain, phase, and inclination errors. They gave a sufficient condition for recovering the steering matrix from the covariance matrix before estimating DOAs. We ask whether the steering matrix is locally identifiable from the covariance matrix even when the shift and equal-magnitude constraints admit a continuum of solutions for each column.

We express each steering vector in signal subspace coordinates. Rank-one lifting~\cite{veen1996,chabriel2008} makes the constraints linear in the outer product of the coordinate vector with itself. Recovery is possible if the true outer products span the kernel of this linear map. When this \emph{strong-kernel condition} fails, the kernel dimension alone does not determine whether other rank-one solutions exist. For uncorrelated sources, the power-weighted outer products of the steering vectors sum to the signal covariance matrix. This restricts the search to unitary rotations of a covariance factor and leads to joint zero-diagonalization~\cite{fadaili2007,chabriel2008,zhang2011,damm2020}. Covariance coupling also affects estimation accuracy. With a finite number of snapshots, fluctuations in the sample powers alone rescale the steering vectors without changing their phase progressions. Sample cross-correlations between sources can mix the columns and perturb the estimated angles even at high signal-to-noise ratios (SNRs).

The main contributions are as follows:
\begin{itemize}
\item {Local identifiability.} We derive a Jacobian rank condition sufficient for local identifiability of the steering matrix up to column phases and permutation. For uncorrelated sources, we prove that this condition holds generically for a class of arrays composed of short ULAs, even when the strong-kernel condition fails. We further construct an example in which the steering matrix is locally identifiable despite a continuum of solutions for each individual column under the structural constraints alone.
\item {Joint estimation.} \methodname{} (\method{}) uses the structural kernel and permits any positive definite source covariance. For uncorrelated sources, \gmethodname{} (\gmethod{}) estimates a unitary rotation of a factor of the signal covariance matrix. Both methods fit DOAs and orientations jointly without matching local DOA estimates.
\item {Angular accuracy.} Under Gaussian sampling, we derive the local asymptotic angular covariance of unrefined \gmethod{}. At fixed source powers, the first-order contribution of sample cross-correlations scales inversely with the snapshot count and is independent of noise variance.
\item {Likelihood refinement.} Both methods initialize a Gaussian likelihood refinement for uncorrelated sources. We evaluate the likelihood, gradient, and Fisher matrix--vector products using a $K\times K$ factorization. We establish local conditions for one-step and iterative estimates to attain the matched Cram\'er--Rao bound asymptotically~\cite{stoica2001crb}.
\end{itemize}
Sections~\ref{sec:model} and~\ref{sec:structure} present the model and estimators. Sections~\ref{sec:ident} and~\ref{sec:statistics} analyze identifiability, sensitivity, and statistical accuracy. Section~\ref{sec:experiments} reports numerical results.

\textit{Notation:} Scalars are denoted by nonbold letters, vectors by bold lowercase letters, and matrices by bold uppercase letters. The superscripts $(\cdot)^{\mathsf T}$, $(\cdot)^{\mathsf H}$, $(\cdot)^\dagger$, and $(\cdot)^*$ denote transpose, Hermitian transpose, Moore--Penrose inverse, and operator adjoint, respectively. The overbar denotes complex conjugation. The operators $\operatorname{diag}$ and $\operatorname{Diag}$ extract and construct diagonals, respectively, and $\operatorname{stack}_{r=1}^{q}\bm{v}_r=[\bm{v}_1^{\mathsf T},\ldots,\bm{v}_q^{\mathsf T}]^{\mathsf T}$ vertically concatenates column vectors in index order. Unsubscripted norms are Euclidean for vectors and spectral for matrices. The Frobenius norm is $\|\cdot\|_F$. The symbols $\bm{I}_n$, $\bm{1}$, and $U(n)$ denote the identity matrix, all-ones vector, and unitary group, respectively. The real space $\mathbb H_n$ of Hermitian matrices is equipped with the inner product $\langle\bm{X},\bm{Y}\rangle=\operatorname{Re}\operatorname{tr}(\bm{X}^{\mathsf H}\bm{Y})$ and Frobenius-orthonormal coordinate map $\operatorname{hvec}_n$. Parameter tuples denote column-vector concatenations.

\section{Signal Model and Problem Formulation}\label{sec:model}
\subsection{Array Geometry and Signal Model}
Consider $K$ narrowband far-field sources observed by a partly calibrated array of $J$ synchronized uniform linear subarrays. Subarray $j$ contains $M_j\ge2$ sensors with spacing $d=\lambda/2$, where $\lambda$ is the carrier wavelength, and the complete array contains $M=\sum_jM_j$ sensors. The source count $K<M$ is assumed known. Internal sensor geometries are known, and sensor amplitudes are calibrated across all subarrays. Relative subarray phases and orientations are unknown and remain fixed over the observation interval.

\begin{figure}[!t]
\centering
\includegraphics[width=\columnwidth]{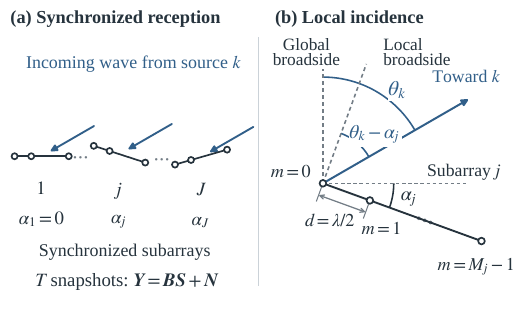}
\caption{Array reception and angular convention. (a) Synchronized uniform linear subarrays observe $K$ sources; the incoming wave from source $k$ is shown. (b) The global DOA $\theta_k$ is measured from the reference broadside, and the local incidence angle is $\theta_k-\alpha_j$. The reference orientation is $\alpha_1=0$, and the sensor spacing is $d=\lambda/2$. Relative subarray placements are schematic.}
\label{fig:array-reception}
\end{figure}

Let $\theta_k$ be the global DOA of source $k$, measured from the reference broadside, and $\alpha_j$ the orientation of subarray $j$, using the convention in Fig.~\ref{fig:array-reception}. The local incidence angle is $\theta_k-\alpha_j$, so adjacent sensors have phase increment $-2\pi(d/\lambda)\sin(\theta_k-\alpha_j)$. For sensor index $m=0,\ldots,M_j-1$, the response is therefore
\begin{equation}\label{eq:steering-law}
b_{jm,k}=\exp\{-\mathrm i\pi m\sin(\theta_k-\alpha_j)+\mathrm i\phi_{jk}\}.
\end{equation}
Here $\phi_{jk}$ is the relative phase of the first sensor of subarray $j$ for source $k$. These phases are free across sources in the estimation model, so the relative subarray positions need not be known. Calibrated amplitudes give $|b_{jm,k}|=1$. We set $\alpha_1=0$ and absorb each source's common phase into its waveform so that $\phi_{1k}=0$.

At snapshot $t$, linear superposition gives
\[
 y_{jm}(t)=\sum_{k=1}^K b_{jm,k}s_k(t)+n_{jm}(t),
\]
where $s_k(t)$ is the source waveform and $n_{jm}(t)$ is additive noise. Define the subarray response $\bm{b}_{jk}=(b_{j0,k},\ldots,b_{j,M_j-1,k})^{\mathsf T}$, stack $\bm{b}_k=\operatorname{stack}_{j=1}^J\bm{b}_{jk}$, and form $\bm{B}=[\bm{b}_1,\ldots,\bm{b}_K]\in\mathbb C^{M\times K}$. Using the same sensor ordering gives $\bm{y}(t)=\bm{B}\bm{s}(t)+\bm{n}(t)$, with $\bm{s}(t)=(s_k(t))_{k=1}^K$. Collecting $T$ synchronized snapshots yields
\begin{equation}\label{eq:signalmodel}
\bm{Y}=\bm{B}\bm{S}+\bm{N}.
\end{equation}
Here $\bm{Y}=[\bm{y}(1),\ldots,\bm{y}(T)]\in\mathbb C^{M\times T}$; $\bm{S}\in\mathbb C^{K\times T}$ and $\bm{N}\in\mathbb C^{M\times T}$ stack source and noise vectors analogously. We assume $\bm{B}$ has full column rank, without requiring any individual subarray to resolve all $K$ sources.

\subsection{Covariance Structure and Estimation Problem}
The source and noise vectors have zero mean and are uncorrelated with each other. The source covariance matrix is $\bm{P}=\mathbb E[\bm{s}(t)\bm{s}(t)^{\mathsf H}]\succ0$. The noise is spatially white with covariance matrix $\nu\bm{I}_M$, $\nu>0$. The observation covariance $\bm{R}=\mathbb E[\bm{y}(t)\bm{y}(t)^{\mathsf H}]$ is
\begin{equation}\label{eq:covmodel}
\bm{R}=\bm{B}\bm{P}\bm{B}^{\mathsf H}+\nu\bm{I}_M.
\end{equation}
The source covariance may be nondiagonal; additional assumptions are stated where required below.

Since $\bm{P}\succ0$ and $\bm{B}$ has full column rank, $\operatorname{range}(\bm{R}-\nu\bm{I}_M)=\operatorname{range}(\bm{B})$. Hence the leading $K$ eigenvectors of $\bm{R}$ span the signal subspace. For an orthonormal basis $\bm{U}_s\in\mathbb C^{M\times K}$, there is an invertible $\bm{V}\in\mathbb C^{K\times K}$ such that
\begin{equation}\label{eq:commonframe}
\bm{B}=\bm{U}_s\bm{V}.
\end{equation}
Every subarray block uses this same coordinate transformation. A complete collection of source-coordinate columns is called a \emph{source frame}, with column phases and a common source permutation understood. From the observations, form
\begin{equation}\label{eq:sample-covariance}
\widehat{\bm{R}}=\bm{Y}\bm{Y}^{\mathsf H}/T
\end{equation}
and let $\widehat{\bm{U}}_s$ contain its leading $K$ eigenvectors, equivalently the leading left singular vectors of $\bm{Y}$.

Given $\bm{Y}$, $K$, and the known internal subarray geometries, the objective is to estimate $\bm{g}=(\bm{\theta},\bm{\alpha}_{2:J})$, where $\bm{\theta}=(\theta_k)_{k=1}^K$. Relative phases, the source covariance, and the noise variance are nuisance parameters. The geometry is restricted to a declared domain $\mathcal G$ satisfying $-\pi/2<\theta_k-\alpha_j<\pi/2$ for every $j,k$, which fixes the local-angle readout branch. A common source permutation represents the same estimate. The methods below exploit the shared coordinates in~\eqref{eq:commonframe} to recover structured source columns and then fit their common geometry.

\section{Proposed Structured Recovery Methods}\label{sec:structure}\label{sec:algorithm}
\begin{figure*}[t]
\centering
\includegraphics[width=\textwidth]{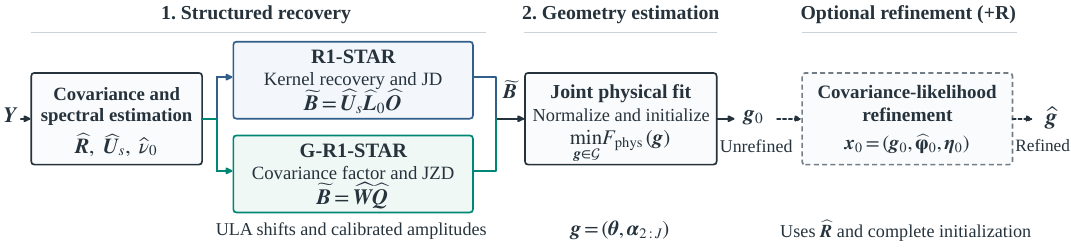}
\caption{Overview of \method{} and \gmethod{}. The two structural recovery routes share a joint physical fit, which returns the unrefined geometry $\bm{g}_0$. Optional covariance-likelihood refinement uses $\widehat{\bm{R}}$ and the complete initializer $\bm{x}_0=(\bm{g}_0,\widehat{\bm{\varphi}}_0,\bm{\eta}_0)$ to produce $\widehat{\bm{g}}$. The covariance-constrained route and refinement use the uncorrelated-source model.}
\label{fig:method-overview}
\end{figure*}

We first develop \method{} under the strong-kernel condition and then obtain \gmethod{} by imposing covariance compatibility across all recovered columns. This generalization concerns the structural recovery condition within the uncorrelated-source model. \method{} only requires a positive definite source covariance. Both methods use the same joint DOA and orientation fit. Their statistically refined outputs are denoted \method{}+R and \gmethod{}+R. Figure~\ref{fig:method-overview} summarizes the two recovery routes, their shared physical fit, and the optional refinement.

For the common preprocessing, assume $T\ge K$ and $\operatorname{tr}(\widehat{\bm{R}})>0$. Let $\widehat\lambda_1\ge\cdots\ge\widehat\lambda_M$ be the sample eigenvalues. Estimate the noise variance by
\begin{equation}\label{eq:sample-noise}
\widehat\nu_0=\max\left\{\frac{1}{M-K}\sum_{a=K+1}^M\widehat\lambda_a,\nu_{\min}\right\}.
\end{equation}
The average includes all $M-K$ trailing eigenvalues, including zeros when $T<M$. The positive floor $\nu_{\min}$ protects covariance factors and log-power parameters; its numerical definition is given in Section III-A of the supplementary material. The local statistical analysis assumes that this safeguard is inactive near the population model.

\subsection{R1-STAR: Kernel Recovery}
Let $\bm{u}=\bm{U}_s\bm{v}$ be a candidate response and lift its unknown coordinates to $\bm{X}=\bm{v}\bm{v}^{\mathsf H}$. A true ULA block satisfies $u_{j,m+1}=z_ju_{jm}$ with $|z_j|=1$. Therefore its two shifted outer products coincide. If $\bm{U}_j^+$ and $\bm{U}_j^-$ contain the last and first $M_j-1$ rows of subarray block $\bm{U}_j$, respectively, this condition becomes
\begin{equation}\label{eq:structop}
 \mathcal L_j(\bm{X})=\bm{U}_j^+\bm{X}(\bm{U}_j^+)^{\mathsf H}
                 -\bm{U}_j^-\bm{X}(\bm{U}_j^-)^{\mathsf H}=0.
\end{equation}
Calibrated amplitudes also equate the first-sensor powers across subarrays. With $\bm{\upsilon}_j$ denoting the first row of $\bm{U}_j$, the additional equations are
\begin{equation}\label{eq:amplitude-constraint}
 \mathcal L_{0j}(\bm{X})=\bm{\upsilon}_j\bm{X}\bm{\upsilon}_j^{\mathsf H}
                 -\bm{\upsilon}_1\bm{X}\bm{\upsilon}_1^{\mathsf H}=0,\quad j\ge2.
\end{equation}
For nonzero rank-one positive semidefinite $\bm{X}$, these equations describe constant-modulus exponential blocks of common amplitude. They impose the structure of individual steering columns; common orientations across columns are imposed later.

Stack the real Hermitian coordinates of these outputs into $\mathcal L(\bm{X})$. For the orthonormal Hermitian basis $\{\bm{E}_\ell^{(K)}\}$ used by $\operatorname{hvec}_K$, its matrix representation is
\begin{equation}\label{eq:structural-matrix}
 \mathcal L(\bm{X})=\bm{D}\operatorname{hvec}_K(\bm{X}),\qquad
 \bm{D}_{:,\ell}=\mathcal L(\bm{E}_\ell^{(K)}).
\end{equation}
The number of raw real constraints is
\begin{equation}\label{eq:structcount}
 r_0=\sum_j(M_j-1)^2+J-1,
\end{equation}
whereas their independent count is $r_{\rm str}=\operatorname{rank}\bm{D}$. Every true column $\bm{v}_k=\bm{V}_{:,k}$ satisfies $\bm{v}_k\bm{v}_k^{\mathsf H}\in\ker\mathcal L$. The following proposition specializes the rank-one kernel argument in~\cite[Prop.~III.1]{chabriel2008} to these shift and calibrated-amplitude constraints.

\begin{proposition}[Strong-kernel recovery]\label{prop:strong}
If $r_{\rm str}=K^2-K$, then
\begin{equation}\label{eq:strongkernel}
 \ker\mathcal L=\{\bm{V}\operatorname{Diag}(\bm{d})\bm{V}^{\mathsf H}:\bm{d}\in\mathbb R^K\}.
\end{equation}
Its nonzero rank-one positive semidefinite elements are exactly the positive multiples of the true $\bm{v}_k\bm{v}_k^{\mathsf H}$.
\end{proposition}
\begin{proof}
The $K$ true outer products are linearly independent because congruence by $\bm{V}^{-1}$ maps them to the coordinate diagonal matrices. Rank-nullity gives the stated kernel. A rank-one positive semidefinite diagonal matrix has exactly one positive entry.
\end{proof}
Let $\bm{N}_1^{\rm ker},\ldots,\bm{N}_K^{\rm ker}$ be a Hermitian kernel basis. Select a positive metric in their real span and factor it as
\begin{equation}\label{eq:kernel-metric}
 \bm{C}_{\rm met}=\sum_\ell a_\ell \bm{N}_\ell^{\rm ker}=\bm{L}_0\bm{L}_0^{\mathsf H}\succ0.
\end{equation}
The whitened forms are
\begin{equation}\label{eq:kernel-whitening}
 \bm{H}_\ell^{\rm ker}=\bm{L}_0^{-1}\bm{N}_\ell^{\rm ker}\bm{L}_0^{-\mathsf H}.
\end{equation}
Since $\bm{C}_{\rm met}=\bm{V}\bm{\Lambda}_0\bm{V}^{\mathsf H}$ for positive diagonal $\bm{\Lambda}_0$, the unitary matrix $\bm{O}_\star=\bm{L}_0^{-1}\bm{V}\bm{\Lambda}_0^{1/2}$ jointly diagonalizes these forms. Consequently, $\bm{U}_s\bm{L}_0\bm{O}_\star=\bm{B}\bm{\Lambda}_0^{1/2}$ recovers the source columns up to phase, scale, and permutation. The lifting and whitening steps connect to established algebraic recovery methods~\cite{veen1996,chabriel2008}.

For R1-STAR, construct $\widehat{\bm{D}}$ from $\widehat{\bm{U}}_s$ and take its $K$ smallest right singular directions. The numerical implementation alternates between their trace-constrained span and a positive-definite matrix set, followed by unitary joint diagonalization (JD) with Jacobi rotations~\cite{cardoso1996}. Finite alternating projections only approximate the metric constraints. This route uses the signal subspace and permits a general positive-definite source covariance. Its population justification is Proposition~\ref{prop:strong}; the count $r_0<K(K-1)$ rules that condition out.

\subsection{G-R1-STAR: Covariance-Constrained Recovery}\label{sec:covariance-recovery}
We now specialize to mutually uncorrelated sources, with $\bm{P}=\operatorname{Diag}(p_1,\ldots,p_K)$ and $p_k>0$. The columns of $\bm{C}=\bm{B}\bm{P}^{1/2}$ are positive scalings of the steering columns and retain their shift and calibrated-amplitude constraints. Factor the signal covariance in subspace coordinates:
\begin{equation}\label{eq:statfactor}
 \bm{L}_s\bm{L}_s^{\mathsf H}=\bm{U}_s^{\mathsf H}(\bm{R}-\nu \bm{I}_M)\bm{U}_s.
\end{equation}
Then $\bm{W}=\bm{U}_s\bm{L}_s$ and $\bm{C}$ satisfy $\bm{W}\bm{W}^{\mathsf H}=\bm{C}\bm{C}^{\mathsf H}$. Since both have rank $K$, a unitary $\bm{Q}_\star$ satisfies $\bm{W}\bm{Q}_\star=\bm{C}$. Thus a single unitary search enforces compatibility with the complete signal covariance.

Each scalar structural equation is $\bm{u}^{\mathsf H}\bm{\Xi}_r\bm{u}=0$ for a fixed Hermitian constraint matrix $\bm{\Xi}_r\in\mathbb H_M$ in sensor space. Define $\bm{H}_r=\bm{W}^{\mathsf H}\bm{\Xi}_r\bm{W}$. The population residual is
\begin{equation}\label{eq:jzdobjective}
 \bm{f}(\bm{Q})=\operatorname{stack}_{r=1}^{r_0}\operatorname{diag}(\bm{Q}^{\mathsf H}\bm{H}_r\bm{Q}),
 \qquad \bm{Q}\in U(K).
\end{equation}
Here $\bm{f}(\bm{Q})\in\mathbb R^{Kr_0}$, and $\operatorname{stack}_r$ below abbreviates $\operatorname{stack}_{r=1}^{r_0}$. The true frame gives $\bm{f}(\bm{Q}_\star)=0$. Minimizing the squared residual is an instance of established joint zero-diagonalization (JZD)~\cite{fadaili2007,chabriel2008,zhang2011}. Here, the forms are induced by the array constraints, and covariance compatibility restricts the search to $U(K)$. The complete-frame Jacobian in Section~\ref{sec:ident} supplies a local recovery condition without requiring a $K$-dimensional structural kernel.

Using the same spectral floor $\nu_{\min}$ as in~\eqref{eq:sample-noise}, form
\begin{equation}\label{eq:sample-factor}
 \widehat{\bm{W}}=\widehat{\bm{U}}_s\operatorname{Diag}\!\left(
 \sqrt{\max\{\widehat\lambda_k-\widehat\nu_0,\nu_{\min}\}}\right)_{k=1}^K.
\end{equation}
Set $\widehat{\bm{H}}_r=\widehat{\bm{W}}^{\mathsf H}\bm{\Xi}_r\widehat{\bm{W}}$ and define the centered diagonal map $\mathcal D_0(\bm{X})=\operatorname{diag}(\bm{X})-K^{-1}\operatorname{tr}(\bm{X})\bm{1}$. G-R1-STAR solves
\begin{equation}\label{eq:sample-jzd}
 \min_{\bm{Q}\in U(K)}\ \widehat F(\bm{Q}),\qquad
 \widehat F(\bm{Q})=\sum_r\|\mathcal D_0(\bm{Q}^{\mathsf H}\widehat{\bm{H}}_r\bm{Q})\|^2.
\end{equation}
The uncentered objective used in the implementation differs from~\eqref{eq:sample-jzd} by the constant $\sum_r\lvert\operatorname{tr}(\widehat{\bm{H}}_r)\rvert^2/K$, so both yield identical updates. Starting from $\bm{Q}=\bm{I}_K$, cyclic Jacobi rotations minimize the objective over two columns at a time. Each rotation follows from a minimum-eigenvalue direction of a real $3\times3$ Gram matrix; the kernel JD uses a maximum-eigenvalue direction. The rotation formulas and sweep budgets are given in Section III-A of the supplementary material. These steps decrease the structural objective, but do not guarantee selection of the correct local solution. The recovered columns are $\widetilde{\bm{B}}=\widehat{\bm{W}}\widehat{\bm{Q}}$.

\subsection{Joint DOA and Orientation Fitting}
Normalize the recovered columns from either route as $\bm{n}_k=\widetilde{\bm{b}}_k/\|\widetilde{\bm{b}}_k\|$, and denote their subarray blocks by $\bm{n}_{jk}$. This removes their arbitrary positive scales. Adjacent-sensor correlations preserve the common source ordering:
\begin{equation}\label{eq:geometry-correlation}
 r_{jk}=\sum_{m=0}^{M_j-2}\overline{n_{jm,k}}n_{j,m+1,k}.
\end{equation}
For $r_{jk}\ne0$, their principal arguments give local-angle seeds
\begin{equation}\label{eq:geometry-initializer}
 \widehat\beta_{jk}=\arcsin\{-\operatorname{Arg}(r_{jk})/\pi\}.
\end{equation}
Set $\alpha_1^{(0)}=0$ and initialize the other orientations by
\begin{equation}\label{eq:orientation-initializer}
 \alpha_j^{(0)}=\operatorname{median}_k(\widehat\beta_{1k}-\widehat\beta_{jk}),
 \qquad j\ge2.
\end{equation}
Clip these seeds to the declared orientation intervals before forming
\begin{equation}\label{eq:doa-initializer}
 \theta_k^{(0)}=J^{-1}\sum_j(\widehat\beta_{jk}+\alpha_j^{(0)}).
\end{equation}
Clipping the DOA seeds to their working intervals gives a feasible starting geometry in $\mathcal G$.

For a candidate geometry $\bm{g}$, define $(\bm{a}_{jk})_m=e^{-\mathrm i\pi m\sin(\theta_k-\alpha_j)}$ and $h_{jk}=\bm{a}_{jk}^{\mathsf H}\bm{n}_{jk}$. Both recovery routes use the joint least-squares fit
\begin{equation}\label{eq:physical-unprofiled}
 \min_{\substack{\bm{g}\in\mathcal G,\;\rho_k\ge0\\\psi_{jk}\in\mathbb R}}
 \sum_{k,j}\|\bm{n}_{jk}-\rho_ke^{\mathrm i\psi_{jk}}\bm{a}_{jk}\|^2.
\end{equation}
Calibrated amplitudes require one common $\rho_k$ across the subarrays of each source. The block phases $\psi_{jk}$ absorb both the relative subarray phases and the arbitrary recovered-column phase, so they are all free during this fit.

For fixed $\bm{g}$, the contribution of column $k$ expands as
\begin{equation}\label{eq:physical-column-expansion}
 \mathcal E_k=1+M\rho_k^2
 -2\rho_k\sum_j\operatorname{Re}(e^{-\mathrm i\psi_{jk}}h_{jk}),
\end{equation}
since $\sum_j\|\bm{n}_{jk}\|^2=1$ and $\sum_j\|\bm{a}_{jk}\|^2=M$. Phase alignment makes each real part equal to $|h_{jk}|$, giving $\psi_{jk}^{\star}=\operatorname{Arg}h_{jk}$ when $h_{jk}\ne0$; a zero correlation leaves its minimizing phase arbitrary. The remaining quadratic has derivative $2M\rho_k-2\sum_j|h_{jk}|$, and hence $\rho_k^{\star}=M^{-1}\sum_j|h_{jk}|$. Substitution gives
\begin{equation}\label{eq:physical-profile}
 F_{\rm phys}(\bm{g})=\sum_k\left[1-
             \frac{\bigl(\sum_j|h_{jk}|\bigr)^2}{M}\right].
\end{equation}
Thus the nonlinear fit retains only the $K+J-1$ geometric variables and enforces a common orientation $\alpha_j$ across all sources. A constrained Broyden–Fletcher–Goldfarb–Shanno (BFGS) fit of this objective, initialized by the feasible seeds, returns $\bm{g}_0$. The domain obeys $|\theta_k-\alpha_j|<\pi/2$; the experiments use a fixed box contained in this branch. Analytical gradients, projections, and line-search settings are given in Section III-B of the supplementary material. At $\bm{g}_0$, the nonzero fitted correlations give $\widehat\phi_{0,jk}=\operatorname{Arg}(h_{jk}\overline h_{1k})$ and $\widehat\phi_{0,1k}=0$, removing the common column phase. These values define the fitted steering matrix $\widehat{\bm{B}}_0$ and complete the unrefined estimator.

Algorithm~\ref{alg:r1star} returns the unrefined geometry and the initial matrix and noise estimates for optional refinement in Algorithm~\ref{alg:refinement}.
\begin{figure}[!t]
\begin{ieeealgorithm}{\method{} and \gmethod{}}
\label{alg:r1star}
\begin{algorithmic}[1]
\Require $\bm{Y}$, $K$, subarray indices, angular domain, recovery method,
and numerical budgets.
\Ensure Geometry $\bm{g}_0$, fitted steering matrix $\widehat{\bm{B}}_0$,
and noise estimate $\widehat\nu_0$.
\State Form $\widehat{\bm{R}}$, compute $\widehat{\bm{U}}_s$ from its leading $K$ eigenvectors, and estimate $\widehat\nu_0$ by~\eqref{eq:sample-noise}.
\If{the selected method is \method{}}
  \State Form $\widehat{\bm{D}}$; retain its $K$ smallest right singular directions.
  \State Fit $\widehat{\bm{L}}_0\widehat{\bm{L}}_0^{\mathsf H}\succ0$;
  jointly diagonalize the whitened forms to obtain $\widehat{\bm{O}}$.
  \State $\widetilde{\bm{B}}\gets\widehat{\bm{U}}_s\widehat{\bm{L}}_0\widehat{\bm{O}}$.
\Else
  \State Form $\widehat{\bm{W}}$ using~\eqref{eq:sample-factor}.
  \State Solve~\eqref{eq:sample-jzd} for $\widehat{\bm{Q}}$;
  $\widetilde{\bm{B}}\gets\widehat{\bm{W}}\widehat{\bm{Q}}$.
\EndIf
\State Normalize $\widetilde{\bm{B}}$ and initialize the geometry
using~\eqref{eq:geometry-initializer}--\eqref{eq:doa-initializer}.
\State $\bm{g}_0\gets$ constrained physical fit~\eqref{eq:physical-profile}.
\State Fit the relative phases at $\bm{g}_0$ and form $\widehat{\bm{B}}_0$.
\State \Return $(\bm{g}_0,\widehat{\bm{B}}_0,\widehat\nu_0)$.
\end{algorithmic}
\end{ieeealgorithm}
\end{figure}

\subsection{Covariance-Likelihood Refinement}\label{sec:refinement}
For either recovery route, refinement uses the diagonal-source model. Source and noise vectors are assumed mutually independent, zero-mean proper complex Gaussian, and independent across snapshots. Refinement adjusts geometry and nuisance parameters using the full covariance. Let $\eta_k=\log(p_k/\nu)$, and stack nonreference phases by subarray and then source into $\bm{\varphi}$. The shape parameter is
\begin{equation}\label{eq:shape-parameters}
 \bm{x}=(\bm{g},\bm{\varphi},\bm{\eta})\in\mathbb R^{d_x},\qquad d_x=(J+1)K+J-1.
\end{equation}
The experiments initialize all powers from the average received energy:
\begin{equation}\label{eq:equal-power-initializer}
 \bar p_0=\max\!\left\{\frac{\operatorname{tr}\widehat{\bm{R}}-M\widehat\nu_0}{MK},
                          \frac{\widehat\nu_0}{10}\right\}.
\end{equation}
Together with $\bm{g}_0$, the fitted phases, and the clipped values of $\log(\bar p_0/\widehat\nu_0)$, this defines $\bm{x}_0$. The powers are subsequently optimized separately. Section II-C of the supplementary material gives a componentwise consistent initializer for unequal powers.

Define $\bm{Z}_x=\bm{B}(\bm{x})\operatorname{Diag}(e^{\bm{\eta}/2})$. The covariance separates into a noise scale and shape:
\begin{equation}\label{eq:refinement-covariance}
 \bm{R}(\bm{x},\nu)=\nu \bm{A}(\bm{x}),\qquad \bm{A}(\bm{x})=\bm{I}_M+\bm{Z}_x\bm{Z}_x^{\mathsf H}.
\end{equation}
Minimizing the proper Gaussian negative log-likelihood over $\nu$ gives
\begin{equation}
\label{eq:profile-scale}
 \widehat\nu(\bm{x})=M^{-1}\operatorname{tr}(\bm{A}(\bm{x})^{-1}\widehat{\bm{R}}).
\end{equation}
The remaining objective is
\begin{equation}\label{eq:profile-likelihood}
 F_c(\bm{x})=\log\det \bm{A}(\bm{x})+M\log\widehat\nu(\bm{x}).
\end{equation}
A $K\times K$ Cholesky factorization of $\bm{I}_K+\bm{Z}_x^{\mathsf H}\bm{Z}_x$ evaluates the likelihood, analytical gradient, and Fisher products. The implementation retains every singular component of $\bm{Y}$ when compressing the snapshots, thereby preserving $\bm{Y}\bm{Y}^{\mathsf H}$ exactly. Section III-C of the supplementary material gives the evaluation formulas.

For $\bm{A}_a=\partial \bm{A}/\partial x_a$ and $\kappa_a=\operatorname{tr}(\bm{A}^{-1}\bm{A}_a)$, define the shape-information block
\begin{equation}\label{eq:shape-fisher}
 F_{ab}=\operatorname{Re}\operatorname{tr}(\bm{A}^{-1}\bm{A}_a\bm{A}^{-1}\bm{A}_b).
\end{equation}
Eliminating the unknown noise scale gives the per-snapshot information~\cite{stoica2001crb,besson2013}
\begin{equation}\label{eq:scale-fisher}
 \bm{\mathcal{F}}(\bm{x})=\bm{F}-M^{-1}\bm{\kappa}\bm{\kappa}^{\mathsf T}.
\end{equation}
At outer iterate $\bm{x}^{(h)}$, preconditioned conjugate gradient (PCG) approximately solves a damped Fisher system,
\begin{equation}\label{eq:fisher-direction}
 [\bm{\mathcal{F}}(\bm{x}^{(h)})+\mu_h \bm{D}_h]\bm{d}_h=-\nabla F_c(\bm{x}^{(h)}),
\end{equation}
where $\bm{D}_h$ is a positive diagonal scale. The direction is scaled to limit its coordinate changes and projected onto the parameter box. Writing the resulting feasible displacement as $\bm{s}_h$, the candidate is
\begin{equation}\label{eq:iterative-update}
 \bm{x}_{\rm cand}=\bm{x}^{(h)}+\bm{s}_h.
\end{equation}
A finite candidate is accepted only if $F_c(\bm{x}_{\rm cand})<F_c(\bm{x}^{(h)})$. Acceptance reduces the damping; rejection retains the current iterate and increases it. The reported experiments allow at most $H_{\max}=100$ outer attempts, including rejected candidates, with the stopping rules in Section III-D of the supplementary material. PCG iterations update a linear solve at fixed $\bm{x}^{(h)}$; an accepted outer step refreshes the likelihood and information. The same subsection records the PCG, preconditioning, and damping settings.

Algorithm~\ref{alg:refinement} gives the shared refinement.
Applied after the two routes in Algorithm~\ref{alg:r1star}, it produces
\method{}+R and \gmethod{}+R, respectively.
\begin{figure}[!t]
\begin{ieeealgorithm}{Damped Fisher refinement}
\label{alg:refinement}
\begin{algorithmic}[1]
\Require $\widehat{\bm{R}}$, $(\bm{g}_0,\widehat{\bm{B}}_0,\widehat\nu_0)$,
parameter bounds, and outer-attempt budget $H_{\max}$.
\Ensure Refined geometry $\widehat{\bm{g}}$.
\State Sort DOAs and the corresponding columns of $\widehat{\bm{B}}_0$;
form $\bm{x}_0$ with the fitted phases and power-ratio seeds.
\State $\bm{x}\gets \bm{x}_0$, $\mu\gets10^{-2}$, and rejection count $r\gets0$.
\For{$h=1,\ldots,H_{\max}$}
  \State Evaluate $F_c(\bm{x})$, $\nabla F_c(\bm{x})$, the Fisher operator,
  and its diagonal scale $\bm{D}$.
  \State Approximately solve~\eqref{eq:fisher-direction} by PCG;
  replace a non-descent direction by $-\bm{D}^{-1}\nabla F_c(\bm{x})$.
  \State Scale the direction and project onto the parameter box
  to obtain $\bm{x}_{\rm cand}$ using~\eqref{eq:iterative-update}.
  \If{$\bm{x}_{\rm cand}$ and $F_c(\bm{x}_{\rm cand})$ are finite and
  $F_c(\bm{x}_{\rm cand})<F_c(\bm{x})$}
    \State $\bm{x}\gets \bm{x}_{\rm cand}$;
    $\mu\gets\max(\mu/2,10^{-7})$; $r\gets0$.
  \Else
    \State $\mu\gets\min(5\mu,10^9)$; $r\gets r+1$.
  \EndIf
  \If{a stopping rule in Supplementary Section III-D holds}
    \State \textbf{break}.
  \EndIf
\EndFor
\State \Return $\widehat{\bm{g}}$, the geometry block of $\bm{x}$.
\end{algorithmic}
\end{ieeealgorithm}
\end{figure}

For statistical analysis, the exact undamped full step is
\begin{equation}\label{eq:one-step-update}
 \bm{x}_1=\bm{x}_0-\bm{\mathcal{F}}(\bm{x}_0)^{-1}\nabla F_c(\bm{x}_0).
\end{equation}

\subsection{Computational Cost}
Storing the JZD forms costs $O(r_0K^2)$, and a pair sweep costs $O(r_0K^3)$. Kernel recovery additionally decomposes the $r_0\times K^2$ structural matrix and constructs its positive metric. A physical objective/gradient evaluation costs $O(MK)$, with the inverse-BFGS matrix requiring $O((K+J)^2)$ storage. With the full thin-singular value decomposition (SVD) compression of rank $r=\min(M,T)$, each likelihood/gradient evaluation costs $O(MrK+MK^2+K^3)$. Each cached Fisher product costs $O(MK^2)$; its additional workspace is $O(MK+K^2+d_x)$. Total refinement cost includes all outer attempts and inner products, in addition to the shared data decomposition.

\section{Identifiability and Local Stability}\label{sec:ident}
Under the uncorrelated-source model of Section~\ref{sec:covariance-recovery}, \gmethod{} estimates a complete collection of source columns. This section establishes a local recovery condition, shows that it is attainable in physical short-subarray arrays, and relates its conditioning to estimation sensitivity. The strong-kernel condition of Proposition~\ref{prop:strong} remains sufficient for the kernel route; the joint-frame analysis also covers larger structural kernels.

\subsection{Local Recovery of the Complete Source Frame}
Let $\bm{C}=\bm{W}\bm{Q}_\star=\bm{B}\bm{P}^{1/2}$. Express the structural forms in true source coordinates as
\begin{equation}\label{eq:trueforms}
 \bm{T}_r=\bm{Q}_\star^{\mathsf H}\bm{H}_r\bm{Q}_\star=\bm{C}^{\mathsf H}\bm{\Xi}_r\bm{C}.
\end{equation}
Every $\bm{T}_r$ is Hermitian with zero diagonal. After fixing column phases, a nearby unitary frame can be written as $\bm{Q}=\bm{Q}_\star e^{\bm{\Omega}}$, where $\bm{\Omega}^{\mathsf H}=-\bm{\Omega}$ and $\operatorname{diag}\bm{\Omega}=0$. The resulting tangent space has $K(K-1)$ real dimensions. Differentiating the structural residual gives
\begin{equation}\label{eq:framejac}
 \mathcal J(\bm{\Omega})=\operatorname{stack}_r
                 \operatorname{diag}(\bm{T}_r\bm{\Omega}-\bm{\Omega} \bm{T}_r).
\end{equation}
Thus injectivity of $\mathcal J$ means that every nonzero infinitesimal mixing of the source columns changes at least one measured structural constraint.

\begin{proposition}[Local frame regularity]\label{prop:regular}
If $\mathcal J$ is injective on the phase-fixed tangent space, the true frame is locally isolated modulo column phases, and the squared residual has a positive definite Hessian in these coordinates. For $K\ge2$, injectivity requires $r_{\rm str}\ge K$, where $r_{\rm str}=\operatorname{rank}\bm{D}$.
\end{proposition}
\begin{proof}
An invertible Jacobian minor gives local isolation by the inverse function theorem. At a zero residual, the Hessian is $2\mathcal J^*\mathcal J$. Invertible congruence gives $\dim_{\mathbb R}\operatorname{span}\{\bm{T}_r\}=r_{\rm str}$. Each independent form contributes at most $K-1$ diagonal derivatives because their sum is zero. Hence $\operatorname{rank}\mathcal J\le r_{\rm str}(K-1)$.
\end{proof}
The count $r_{\rm str}\ge K$ is necessary for this regularity criterion and does not alone prove recoverability. It nevertheless leaves substantial room below the strong-kernel requirement $r_{\rm str}=K(K-1)$. Positive source powers preserve the Jacobian rank: both real tangent columns associated with a source pair $(a,b)$ are scaled by $\sqrt{p_ap_b}$. Their magnitudes still affect conditioning. For $K=1$, no frame-mixing coordinates are present.

\subsection{A Physical Short-Subarray Recovery Regime}
To verify that the preceding distinction occurs in physical arrays, consider the translation submodel
\begin{equation}\label{eq:translation}
 \phi_{jk}=-\pi t_j\sin\theta_k\pmod{2\pi},\qquad t_1=0,
\end{equation}
where $t_j$ is measured in half-wavelengths. This submodel generates physically related phases; the estimator continues to treat them as unknown free phases. Four three-sensor subarrays supply $r_0=4(3-1)^2+3=19$ real structural equations. Therefore the strong-kernel condition is impossible for $K\ge5$.

\begin{theorem}[Short-array physical genericity]\label{thm:physical}
Consider four three-element subarrays with the steering law~\eqref{eq:steering-law}, translation phases~\eqref{eq:translation}, and $\bm{t}=(0,17,39,68)$. For every $1\le K\le11$, the frame Jacobian is generically full column rank as DOAs and orientations vary in a connected open physical parameter domain containing the regular construction in the proof. Its full-rank set is open, dense, and of full Lebesgue measure. This conclusion also holds when translations vary jointly. For $5\le K\le11$, local frame regularity holds despite failure of the strong-kernel condition.
\end{theorem}
\begin{proof}[Proof outline]
The construction in Section I-A of the supplementary material has eleven sources, steering rank $11$, structural rank $19$, and frame-Jacobian rank $110$, verified by nonzero exact algebraic minors. Restricting the sources restricts $\bm{T}_r$ to principal submatrices. Zero-padding a restricted tangent perturbation shows that injectivity passes to each source subset. Every source count therefore has a nonzero real analytic minor in the physical parameter family. The zero set of that minor has empty interior and measure zero. Positive powers preserve rank, and $19<K(K-1)$ for $K\ge5$.
\end{proof}
At the eleven-source construction, the lifted kernel has dimension $121-19=102$. More strongly, each true source ray has a five-dimensional local family satisfying the individual shift and equal-amplitude constraints. Section I-B of the supplementary material proves this statement using the rank of the individual-column derivative. The complete covariance-compatible frame is locally isolated even though the columns are ambiguous when constrained independently.

The same condition also supports the subsequent covariance fit.
\begin{corollary}[Covariance regularity]\label{cor:fisherregular}
Assume $K<M$, $\bm{B}$ has full column rank, $p_k,\nu>0$, and $M_j\ge2$. Fix $\alpha_1=\phi_{1k}=0$ and suppose $\cos(\theta_k-\alpha_j)\ne0$ for all $j,k$. If $\mathcal J$ is injective, the real Jacobian of the complete diagonal-source, free-phase covariance model has full column rank, and its proper Gaussian Fisher information is positive definite.
\end{corollary}
A covariance-null perturbation gives $\delta\nu=0$ and $\delta \bm{C}=\bm{C}\bm{\Omega}$ with $\bm{\Omega}$ skew-Hermitian. Frame regularity eliminates its off-diagonal part. The reference first-sensor coefficients then eliminate its diagonal part and power changes; adjacent-sensor ratios eliminate the remaining geometry and phase changes. Section I-C1 of the supplementary material gives the detailed proof. The scale-profiled information~\eqref{eq:scale-fisher} is consequently positive definite under these conditions.

\subsection{Local Sensitivity}\label{sec:stability}
Uniqueness and perturbation sensitivity are closely related in joint diagonalization~\cite{afsari2008}. Here we obtain the local response directly from the frame Jacobian of the array constraints.
Let $\bm{J}_{\rm fr}$ represent~\eqref{eq:framejac} in real Frobenius-orthonormal tangent coordinates $\bm{u}$. For a smooth $O(\varepsilon)$ perturbation of the forms, let $\bm{e}$ denote the residual induced at the true frame. The nearby least-squares solution obeys
\begin{equation}\label{eq:localstability}
 \widehat{\bm{u}}=-(\bm{J}_{\rm fr}^{\mathsf T}\bm{J}_{\rm fr})^{-1}
                  \bm{J}_{\rm fr}^{\mathsf T}\bm{e}+O(\varepsilon^2).
\end{equation}
Its leading error therefore satisfies
\begin{equation}\label{eq:local-frame-bound}
 \|\widehat{\bm{u}}\|\le\frac{\|\bm{e}\|}{\sigma_{\min}(\bm{J}_{\rm fr})}
                         +O(\varepsilon^2).
\end{equation}
These expressions follow by differentiating the local normal equations; Section I-C2 of the supplementary material gives the argument. Centering the sample diagonal residuals leaves the response unchanged because their removed constant components are orthogonal to the Jacobian range. Angular readout additionally becomes sensitive near endfire through $1/|\cos(\theta_k-\alpha_j)|$, while the covariance factor depends on the signal--noise spectral gap. The next section propagates these effects jointly.

\section{Statistical Performance}\label{sec:statistics}
Assume independent proper complex Gaussian snapshots under the diagonal-source, free-phase covariance model, with fixed dimensions, full-column-rank $\bm{B}$, and $p_k,\nu>0$. The true parameter is interior to the working domain, all local angular cosines are nonzero, and the spectral floors and parameter clipping are inactive in its neighborhood. Source labels and phases are represented in a fixed local chart. The limits below take $T\to\infty$ at a fixed positive noise level. We first analyze the unrefined \gmethod{} output and then state refinement conditions applicable to either initializer.

\subsection{Finite-Snapshot Compatibility and Geometric Error}
Even with uncorrelated population sources, empirical source cross-correlations are generally nonzero. This limits what a unitary correction of the empirical factor can recover.
\begin{proposition}[Empirical-factor compatibility]\label{prop:empirical-compatibility}
Suppose $\bm{Y}=\bm{B}\bm{S}$ is noiseless, $\bm{B}$ and $\bm{S}$ have full column and row rank, respectively, and $\bm{W}\bm{W}^{\mathsf H}=\bm{Y}\bm{Y}^{\mathsf H}/T$ with $\bm{W}\in\mathbb C^{M\times K}$. A unitary $\bm{Q}$, permutation $\bm{\Pi}$, and invertible diagonal $\bm{D}_{\rm col}$ satisfying $\bm{W}\bm{Q}=\bm{B}\bm{\Pi} \bm{D}_{\rm col}$ exist if and only if $\bm{S}\bm{S}^{\mathsf H}/T$ is diagonal.
\end{proposition}
For necessity, equate the outer products of the two sides and apply $\bm{B}^\dagger$ on the left and $(\bm{B}^\dagger)^{\mathsf H}$ on the right. Conversely, if the sample source covariance is diagonal, $\bm{B}(\bm{S}\bm{S}^{\mathsf H}/T)^{1/2}$ and $\bm{W}$ are full-column-rank factors of the same covariance matrix, so they differ by a right unitary factor. For independent Gaussian sources with $K>1$, the condition fails almost surely at finite $T$. The proposition concerns full-column recovery and gives no lower bound on the DOA error after physical fitting or refinement.

\subsubsection{Covariance perturbation and factor response}
The angular error is obtained by propagating one covariance perturbation through factor estimation, frame recovery, and physical fitting. Section II-A of the supplementary material derives the intermediate differentials.

For $\bm{E}=\widehat{\bm{R}}-\bm{R}$, the covariance CLT gives $\sqrt T\,\operatorname{hvec}_M(\bm{E})\Longrightarrow\mathcal N(0,\bm{V}_R)$, where~\cite{goodman1963}
\begin{equation}\label{eq:covariance-error-covariance}
 (\bm{V}_R)_{ab}=\operatorname{Re}\operatorname{tr}
                 (\bm{E}_a^{(M)}\bm{R}\bm{E}_b^{(M)}\bm{R}).
\end{equation}
Here $\{\bm{E}_a^{(M)}\}$ is the Frobenius-orthonormal basis associated with $\operatorname{hvec}_M$. Thus $\bm{V}_R/T$ describes the covariance uncertainty entering all subsequent stages.

The covariance factor is defined only up to a right unitary transformation. For differentiation, align its local representative to $\bm{C}$ so that $\bm{C}^{\mathsf H}\widehat{\bm{W}}_{\rm al}$ is Hermitian positive definite, with $\widehat{\bm{W}}_{\rm al}=\bm{C}$ at the population model. Denote its differential by $\mathcal L_W[\bm{E}]$. Section II-A1 of the supplementary material constructs this response from a uniquely solvable Sylvester equation. The construction requires a signal--noise spectral gap but allows repeated positive signal eigenvalues.

\subsubsection{Coupled structural response}
The perturbed factor generally violates the structural constraints even before the frame is adjusted. Write $\bm{\Omega}(\bm{u})$ in the phase-fixed tangent coordinates of Section~\ref{sec:stability}. The centered JZD residual linearizes to $\bm{e}[\bm{E}]+\bm{J}_{\rm fr}\bm{u}$, where the residual induced by the factor alone is
\begin{equation}\label{eq:frontend-jzd-forcing}
 \bm{e}[\bm{E}]=\operatorname{stack}_r\mathcal D_0\!\left(
 \mathcal L_W[\bm{E}]^{\mathsf H}\bm{\Xi}_r\bm{C}
 +\bm{C}^{\mathsf H}\bm{\Xi}_r\mathcal L_W[\bm{E}]\right).
\end{equation}
The frame correction compensates for the component of this residual in the range of $\bm{J}_{\rm fr}$. On the regular local branch, the least-squares normal equations give the frame response and hence the complete recovered-column response:
\begin{align}
 \mathcal L_u[\bm{E}]&=-(\bm{J}_{\rm fr}^{\mathsf T}\bm{J}_{\rm fr})^{-1}
                      \bm{J}_{\rm fr}^{\mathsf T}\bm{e}[\bm{E}],
 \label{eq:frontend-frame-response}\\
 \mathcal L_C[\bm{E}]&=\mathcal L_W[\bm{E}]+\bm{C}\bm{\Omega}(\mathcal L_u[\bm{E}]).
 \label{eq:frontend-column-response}
\end{align}
The two terms in~\eqref{eq:frontend-column-response} are driven by the same $\bm{E}$. They must be combined before taking covariances; treating them as independent would discard their cross-covariance. A different factor alignment transfers a tangent rotation between them and leaves the geometry response unchanged. For $K=1$, the frame correction is absent.

\subsubsection{Physical fitting and angular covariance}
The physical fit maps the total column response~\eqref{eq:frontend-column-response} to DOAs and orientations. Column normalization removes the arbitrary scale, and eliminating the block phases projects each angular tangent away from its phase direction. The shared geometry then couples the local angles through $\beta_{jk}=\theta_k-\alpha_j$. The fixed reference $\alpha_1=0$ and nonzero local cosines make the resulting geometry normal equations nonsingular.

At the truth, let $\bm{c}_k=\bm{C}_{:,k}$ and $\bm{n}_k=\bm{c}_k/\|\bm{c}_k\|$. Denote the $j$th subarray block of its normalization differential by $\dot{\bm{n}}_{jk}[\bm{\Delta}_C]$ and the angular tangent after eliminating the block phase by $\bm{d}_{jk}^{\rm ang}$. Put $w_{jk}=\|\bm{d}_{jk}^{\rm ang}\|^2$ and $t_{jk}[\bm{\Delta}_C]=\operatorname{Re}\{(\bm{d}_{jk}^{\rm ang})^{\mathsf H}\dot{\bm{n}}_{jk}[\bm{\Delta}_C]\}$, stacking $(j,k)$ by subarray and then source. Let $\bm{D}_g$ map $\delta\bm{g}$ to $(\delta\theta_k-\delta\alpha_j)_{j,k}$, with $\delta\alpha_1=0$. The geometry response is
\begin{equation}\label{eq:frontend-geometry-response}
 \mathcal L_g[\bm{E}]=
 (\bm{D}_g^{\mathsf T}\operatorname{Diag}(\bm{w})\bm{D}_g)^{-1}
 \bm{D}_g^{\mathsf T}\bm{t}[\mathcal L_C[\bm{E}]].
\end{equation}
Section II-A3 of the supplementary material gives the explicit normalization and projected-tangent derivatives and derives these normal equations.

Let $\Psi_g$ denote the resulting local map from the covariance to $\bm{g}$. Its differential is the real-linear operator
\begin{equation}\label{eq:geometry-influence}
 \mathrm d\Psi_g(\bm{R})[\bm{E}]=\mathcal L_g[\bm{E}]
                     =\bm{L}_g\operatorname{hvec}_M(\bm{E}).
\end{equation}
Here $\bm{L}_g\in\mathbb R^{(K+J-1)\times M^2}$ is constructed by applying the full chain to each Hermitian basis perturbation: its $a$th column is $\mathcal L_g[\bm{E}_a^{(M)}]$. This construction retains the factor--frame dependence and gives a directly evaluable angular covariance.

\begin{theorem}[Local front-end distribution]\label{thm:frontend-distribution}
Suppose $\bm{J}_{\rm fr}$ has full column rank. On the smooth JZD and physical-fit branches through the truth, with local numerical errors $o_p(T^{-1/2})$, the unrefined \gmethod{} geometry satisfies
\begin{equation}\label{eq:frontend-limit}
 \sqrt T(\bm{g}_0-\bm{g}_\star)\Longrightarrow\mathcal N(0,\bm{\Sigma}_g),
\end{equation}
where
\begin{equation}\label{eq:frontend-covariance}
 \bm{\Sigma}_g=\bm{L}_g\bm{V}_R\bm{L}_g^{\mathsf T}.
\end{equation}
The same limit holds for the implemented output when it selects these branches with probability tending to one.
\end{theorem}
\begin{proof}
Section II-A of the supplementary material establishes the local differentiability and derives~\eqref{eq:geometry-influence}. Applying the covariance CLT and the delta method gives~\eqref{eq:frontend-limit} and~\eqref{eq:frontend-covariance}. The stated numerical errors and branch-selection condition leave the limit unchanged.
\end{proof}
The matrix $\bm{\Sigma}_g$ is the covariance of the limiting Gaussian distribution in~\eqref{eq:frontend-limit}. Accordingly, $\bm{\Sigma}_g/T$ is the covariance of the linearized angular error and provides a first-order prediction of DOA and orientation uncertainties on the correct local branch. The factor response, frame normal equations, and physical tangent identify the roles of the spectral gap, frame conditioning, and angular geometry, respectively.

\subsection{The Source-Sampling Contribution}
Write one snapshot as $\bm{y}=\bm{C}\bm{z}+\sqrt\nu \bm{n}$, where $\bm{z}$ and $\bm{n}$ are independent standard proper complex Gaussian vectors. Its centered covariance contribution splits as
\begin{equation}\label{eq:sampling-error-components}
 \bm{y}\bm{y}^{\mathsf H}-\bm{R}=\bm{E}_{ss}+\sqrt\nu \bm{E}_{sn}+\nu \bm{E}_{nn},
\end{equation}
where $\bm{E}_{ss}=\bm{C}(\bm{z}\bm{z}^{\mathsf H}-\bm{I})\bm{C}^{\mathsf H}$, $\bm{E}_{sn}=\bm{C}\bm{z}\bm{n}^{\mathsf H}+\bm{n}\bm{z}^{\mathsf H}\bm{C}^{\mathsf H}$, and $\bm{E}_{nn}=\bm{n}\bm{n}^{\mathsf H}-\bm{I}$. Independence and zero centered moments make these terms pairwise uncorrelated. Hence $\operatorname{Cov}(\operatorname{hvec}_M(\bm{E}))=\bm{V}_R/T$, with
\begin{equation}\label{eq:sampling-covariance-components}
 \bm{V}_R=\bm{V}_{ss}+\nu \bm{V}_{sn}+\nu^2\bm{V}_{nn},
\end{equation}
where $\bm{V}_q=\operatorname{Cov}(\operatorname{hvec}_M(\bm{E}_q))$ for $q\in\{ss,sn,nn\}$. With $\bm{S}_c=\bm{C}\bm{C}^{\mathsf H}$, their entries are
\begin{align}
 (\bm{V}_{ss})_{ab}
 &=\operatorname{Re}\operatorname{tr}(\bm{E}_a^{(M)}\bm{S}_c\bm{E}_b^{(M)}\bm{S}_c),
 \label{eq:sampling-source-covariance}\\
 (\bm{V}_{sn})_{ab}
 &=\operatorname{Re}\operatorname{tr}(\bm{E}_a^{(M)}\bm{S}_c\bm{E}_b^{(M)}
                          +\bm{E}_a^{(M)}\bm{E}_b^{(M)}\bm{S}_c),
 \label{eq:sampling-cross-covariance}\\
 (\bm{V}_{nn})_{ab}&=\delta_{ab}.
 \label{eq:sampling-noise-covariance}
\end{align}
Section II-B of the supplementary material gives the Gaussian moment calculation. For fixed $\bm{C}$ and the unweighted structural objective, the covariance-to-geometry derivative constructed in Section II-A of that material is independent of $\nu$. Applying the same $\bm{L}_g$ to all three contributions yields
\begin{equation}\label{eq:snr-decomposition}
 \bm{\Sigma}_g(\nu)=\bm{\Sigma}_{ss}+\nu\bm{\Sigma}_{sn}+\nu^2\bm{\Sigma}_{nn},
\end{equation}
where $\bm{\Sigma}_q=\bm{L}_g\bm{V}_q\bm{L}_g^{\mathsf T}$ for $q\in\{\mathrm{ss},\mathrm{sn},\mathrm{nn}\}$. All three coefficients are positive semidefinite, and their contributions to the linearized angular-error covariance scale as $1/T$ at fixed $\nu$.

The geometric source term specifically measures empirical cross-correlations. For any real diagonal $\bm{D}$, the path $\bm{C}(\bm{I}+\varepsilon \bm{D})^{1/2}$ changes only source powers. The local structural and physical fits therefore preserve the geometry, implying
\begin{equation}\label{eq:sampling-diagonal-invariance}
 \mathcal L_g[\bm{C}\bm{D}\bm{C}^{\mathsf H}]=0.
\end{equation}
Consequently, the diagonal part of $T^{-1}\sum_t\bm{z}_t\bm{z}_t^{\mathsf H}-\bm{I}$ contributes no first-order angle error; its off-diagonal entries drive $\bm{\Sigma}_{\mathrm{ss}}$. If $\bm{\Sigma}_{\mathrm{ss}}\ne0$, the first-order covariance contribution $\bm{\Sigma}_{\mathrm{ss}}/T$ persists as noise decreases and is reduced by increasing $T$.

\subsection{Refinement and the Matched Information Bound}
For the one-step result below, we assume a root-$T$-consistent initializer for all components of the shape parameter, including the relative phases and power ratios. For arbitrary positive powers, Section II-C of the supplementary material gives a locally consistent per-source covariance projection. The energy-based equal-power seed used in the experiments has the same rate at their equal-power population models when its safeguards do not bias the common power.

\begin{theorem}[Local refinement efficiency]\label{thm:one-step-efficiency}
Assume $\bm{\mathcal{F}}_\star=\bm{\mathcal{F}}(\bm{x}_\star)\succ0$. If $\bm{x}_0-\bm{x}_\star=O_p(T^{-1/2})$ on the correct local branch and numerical errors in the full update~\eqref{eq:one-step-update} are $o_p(T^{-1/2})$, then
\begin{equation}\label{eq:one-step-efficiency}
 \sqrt T(\bm{x}_1-\bm{x}_\star)\Longrightarrow\mathcal N(0,\bm{\mathcal{F}}_\star^{-1}).
\end{equation}
A consistent iterative output $\widehat{\bm{x}}$ on the correct interior branch has the same limit if
\begin{equation}\label{eq:iterative-score-accuracy}
 \|\nabla F_c(\widehat{\bm{x}})\|=o_p(T^{-1/2}).
\end{equation}
\end{theorem}
\begin{proof}
The one-step result follows from cancellation of the first-order initializer error in the efficient-score expansion~\cite{brouste2021}. For the iterative output, expansion around the truth converts the small gradient residual into the same score response. Sections II-D1 and II-D2 of the supplementary material give the respective derivations.
\end{proof}

The matched geometry bound is
\begin{equation}\label{eq:matched-crb}
 \operatorname{CRLB}(\bm{g})=\frac1T\{\bm{\mathcal{F}}_\star^{-1}\}_{gg}.
\end{equation}
The scale Schur complement in~\eqref{eq:scale-fisher} accounts for unknown noise, and the geometry block of the full inverse accounts for unknown phases and individual powers. This bound retains the free-phase estimation model even when data are generated by the translation submodel. The figures use the square root of the averaged corresponding diagonal entries as an RMSE reference.

\section{Numerical Results}\label{sec:experiments}
\begin{figure*}[t]
\centering
\includegraphics[width=\textwidth]{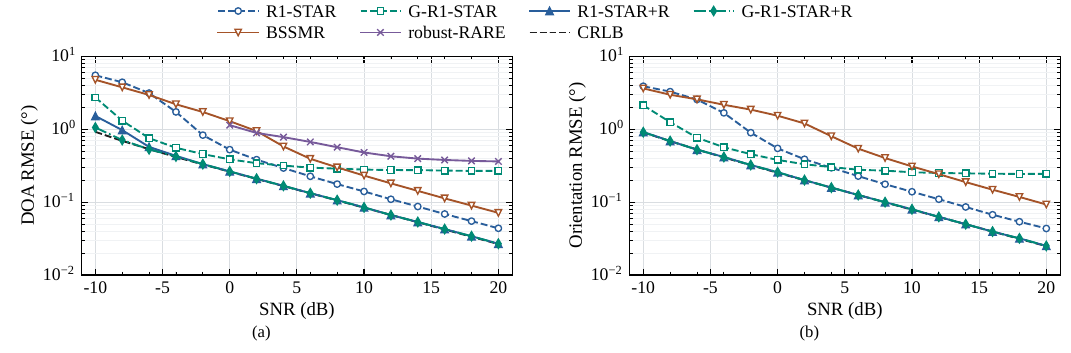}
\caption{DOA (a) and orientation (b) RMSE versus per-source SNR for the regular array: $K=5$, $T=200$, and $a=3^\circ$.}
\label{fig:01_snr_pair}
\end{figure*}

\begin{figure*}[t]
\centering
\includegraphics[width=\textwidth]{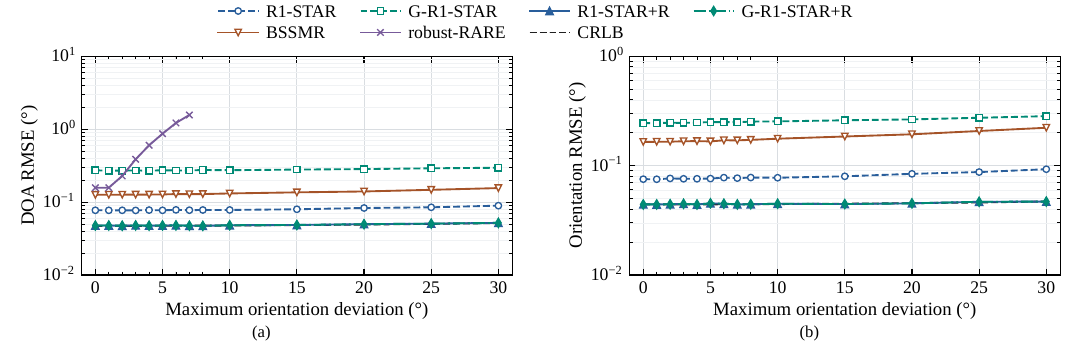}
\caption{DOA (a) and orientation (b) RMSE versus maximum absolute subarray orientation: $K=5$, $T=200$, and SNR $=15$~dB.}
\label{fig:03_tilt_pair}
\end{figure*}

\begin{figure*}[t]
\centering
\includegraphics[width=\textwidth]{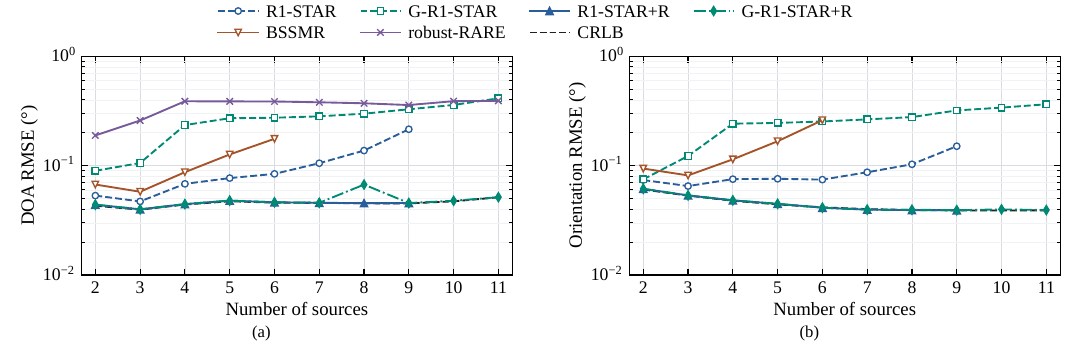}
\caption{DOA (a) and orientation (b) RMSE versus source count: $T=200$, per-source SNR $=15$~dB, and $a=3^\circ$.}
\label{fig:04_sources_pair}
\end{figure*}

\begin{figure*}[t]
\centering
\includegraphics[width=\textwidth]{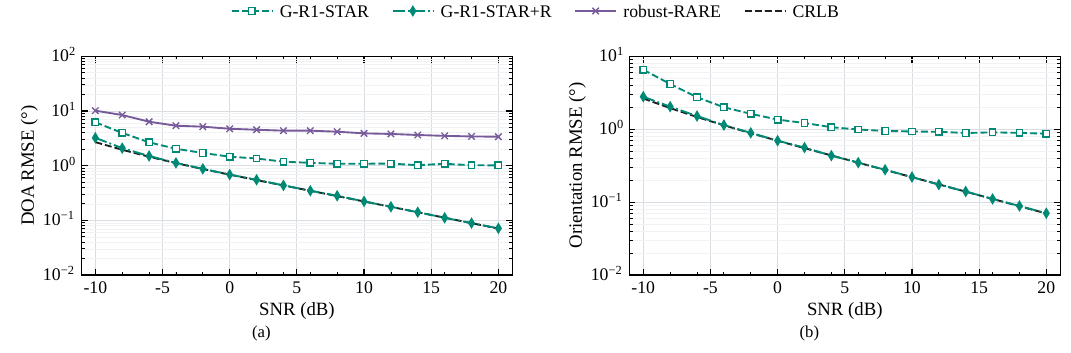}
\caption{DOA (a) and orientation (b) RMSE versus per-source SNR for four three-sensor subarrays: $K=5$, $T=200$, and $a=1^\circ$.}
\label{fig:05_short_4x3_K5_pair}
\end{figure*}

\begin{figure*}[t]
\centering
\includegraphics[width=\textwidth]{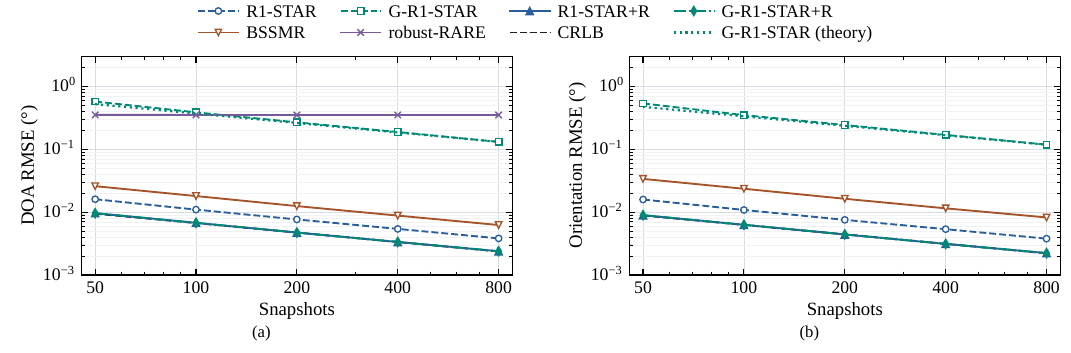}
\caption{DOA (a) and orientation (b) RMSE versus snapshots at 35~dB: $K=5$ and $a=3^\circ$. Dotted curves show the local first-order RMSE prediction for unrefined \gmethod{}.}
\label{fig:06_finite_snapshots_pair}
\end{figure*}

\subsection{Experimental Setup and Reporting}
The regular array has five subarrays with $M_j=(5,4,6,5,4)$ and $M=24$. First-sensor translations $\bm{t}=(0,51.3,169.04,221.34,340.08)$, in half-wavelength units, generate $\phi_{jk}=-\pi t_j\sin\theta_k$; the estimators treat these phases as free unknowns and do not use $\bm{t}$. Unless varied, $K=5$, $T=200$, and the DOAs are $(-19.81,-10.07,-0.12,10.03,19.84)^\circ$. Orientations follow $\bm{\alpha}(a)=a(0,17,-23,19,-8)/23$, with default maximum tilt $a=3^\circ$. All sensors have calibrated unit amplitudes.

Independent proper complex Gaussian sources and noise have covariances $\bm{I}_K$ and $\nu\bm{I}_M$, so $\mathrm{SNR}=10\log_{10}(1/\nu)$ is the \emph{per-source} SNR. Each fixed geometry and DOA setting uses 5000 trials with regenerated source and noise snapshots. All applicable methods share the observations within each trial, receive the correct $K$, use data-based initialization, and are implemented in Python. The DOA and orientation bounds are $[-54^\circ,54^\circ]$ and $[-35^\circ,35^\circ]$, respectively. Algorithm~\ref{alg:refinement} estimates individual source powers using at most 100 outer attempts and the stopping rules in Section III-D of the supplementary material.

We compare \method{}, \gmethod{}, and their refined versions, \method{}+R and \gmethod{}+R, with BSSMR~\cite{su2025} and first-order robust-RARE~\cite{elkader2006}. We compute population ranks using the singular value threshold $10^{-9}\sigma_{\max}$. We report \method{}, \method{}+R, and BSSMR only when their respective population rank conditions hold.

BSSMR follows the structural matrix recovery and two-stage angular fitting procedure in~\cite{su2025}. Its nonunitary joint diagonalization has a 100-iteration limit and rejects ill-conditioned transformations. From the recovered steering entries $\widehat b_{jm,k}$, the unit-modulus adjacent-sensor ratios are formed as
\[
 \widehat r_{jmk}=
 \frac{\overline{\widehat b_{jm,k}}\widehat b_{j,m+1,k}}
 {|\widehat b_{jm,k}||\widehat b_{j,m+1,k}|}.
\]
The affine least-squares solution initializes the nonlinear angular fit
\[
 \min_{\bm{\theta},\bm{\alpha}_{2:J}}
 \sum_{j=1}^{J}\sum_{k=1}^{K}\sum_{m=0}^{M_j-2}
 \left|\widehat r_{jmk}-
 e^{-\mathrm i\pi\sin(\theta_k-\alpha_j)}\right|^2,
\]
with $\alpha_1=0$. The nonlinear fit is performed using the Gauss--Newton procedure of~\cite{su2025}.

Robust-RARE estimates only DOAs using a first-order orientation basis $\bm{P}(\theta)$ with $2J-1$ orthonormal columns and a fixed reference subarray. Its search cost is
\[
 \log\det\!\left[\bm{I}-\bm{P}(\theta)^{\mathsf H}
       \widehat{\bm{U}}_s\widehat{\bm{U}}_s^{\mathsf H}\bm{P}(\theta)\right].
\]
A $0.05^\circ$ grid over $[-54^\circ,54^\circ]$ is followed by at most 45 golden-section steps around each selected minimum. Fewer than $K$ distinct local minima gives an incomplete output.

DOAs are matched by sorting, and orientations retain their subarray indices. For $\bm{q}=\bm{\theta}$ or $\bm{\alpha}_{2:J}$, the root-mean-square error (RMSE) is
\begin{equation}\label{eq:rmse-theta}
 \operatorname{RMSE}_{q}
 =\left[\frac{1}{|\mathcal V_q|d_q}
 \sum_{n\in\mathcal V_q}\|\widehat{\bm{q}}_n-\bm{q}\|^2\right]^{1/2},
\end{equation}
where $d_\theta=K$, $d_\alpha=J-1$, and $\mathcal V_q$ is the set of retained trials. For the proposed methods, all complete finite outputs are retained, including those at the 100-attempt limit.

The Cramér--Rao lower bound (CRLB) curves convert the square root of the average angular variance bound in~\eqref{eq:matched-crb} to degrees. The snapshot sweep in Fig.~\ref{fig:06_finite_snapshots_pair} also shows the first-order RMSE prediction for unrefined \gmethod{} on the correct local branch, labeled ``\gmethod{} (theory)'':
\[
 \operatorname{RMSE}_{q,\mathrm{th}}
 =\frac{180}{\pi}
  \sqrt{\frac{\operatorname{tr}((\bm{\Sigma}_g)_{qq})}{T d_q}},
\]
where $(\bm{\Sigma}_g)_{qq}$ is the DOA or nonreference-orientation block of~\eqref{eq:frontend-covariance} at the scenario parameters. This large-sample prediction includes the coupled factor, frame, and physical-fit responses, but does not account for incorrect branch selection or higher-order errors. The CRLB provides a separate information bound.

\subsection{SNR Dependence}
Fig.~\ref{fig:01_snr_pair} shows an SNR sweep from $-10$ to $20$~dB in 2-dB steps. At $-10$~dB, the unrefined DOA RMSEs are $2.7219^\circ$ for \gmethod{} and $5.4773^\circ$ for \method{}. As SNR increases, the kernel route becomes more accurate, while the covariance-route errors level off. The RMSEs of both refined estimators decrease with SNR and approach the CRLB at moderate and high SNR, with \gmethod{} providing the more effective initializer in the lowest-SNR DOA cases. The available conditional robust-RARE curve remains above the refined estimates.

\subsection{Unknown Subarray Orientations}
Fig.~\ref{fig:03_tilt_pair} varies $a$ over $0,1,\ldots,8,10,15,20,25,30^\circ$ at 15~dB. Orientations remain unknown even when their true values are zero. Both recovery routes remain accurate across the sweep: at $a=30^\circ$, both refined DOA RMSEs are $0.0519^\circ$, close to the $0.0516^\circ$ bound, and the orientation errors also remain near their bounds. The exact local-angle model requires no small-tilt approximation. The first-order robust-RARE implementation has no reported DOA points at the tested $a\ge8^\circ$.

\subsection{Source Count and Recovery Range}\label{sec:source-count}
The source-count sweep takes the first $K$ entries of
\[
\begin{aligned}
\bm{\vartheta}=(&-0.12,10.03,-10.07,19.84,-19.81,29.88,\\
           &-30.01,39.93,-40.40,50.02,-50.38)^\circ,
\end{aligned}
\]
sorted before generating the observations. Fig.~\ref{fig:04_sources_pair} varies $K$ from 2 to 11 at 15~dB. Every individual subarray has fewer sensors than sources for $K\ge7$. The kernel condition holds through $K=9$; for $K=10,11$, the 79 structural constraints cannot supply rank $K(K-1)$. BSSMR is applicable through $K=6$ under its 33-row constraint test. The covariance-frame Jacobian remains full column rank, and \gmethod{} supplies estimates throughout the scan. Refinement improves both angular metrics beyond the strong-kernel regime: at $K=11$, \gmethod{}+R attains a DOA RMSE of $0.05145^\circ$, compared with the $0.05132^\circ$ bound.

\subsection{Four Three-Sensor Subarrays}
The compact array uses $M_j=3$, $\bm{t}=(0,17,39,68)$, $K=5$, $T=200$, and $\bm{\alpha}=(0,17,-23,19)^\circ/23$. Its structural rank is 19, below the required 20 for kernel recovery, whereas the covariance-frame Jacobian has rank 20. Fig.~\ref{fig:05_short_4x3_K5_pair} tests this short-subarray recovery regime from $-10$ to $20$~dB. The unrefined errors level off, while both refined angular errors decrease throughout the scan. At 20~dB, the refined DOA and orientation RMSEs are $0.0713^\circ$ and $0.0703^\circ$, versus bounds of $0.0705^\circ$ and $0.0698^\circ$.

\subsection{High-SNR Snapshot Dependence}
Fig.~\ref{fig:06_finite_snapshots_pair} shows regular-array results at 35~dB for $T\in\{50,100,200,400,800\}$. This sweep examines snapshot dependence at a fixed high SNR, where the source-sampling contribution is more visible. The first-order angular RMSE scales as $T^{-1/2}$ by~\eqref{eq:frontend-covariance}. The unrefined covariance-route errors approach their theoretical prediction but remain above the kernel-route errors. For unit-power Gaussian sources, $\mathbb E\|\operatorname{off}(\bm{S}\bm{S}^{\mathsf H}/T)\|_F^2=K(K-1)/T$. These empirical cross-correlations diminish with more snapshots but persist when only additive noise is reduced. The theory curve captures their contribution consistently with~\eqref{eq:snr-decomposition}. Both refined routes closely follow the bound; at $T=50$, \gmethod{}+R attains a DOA RMSE of $0.00961^\circ$, versus the $0.00946^\circ$ bound.

\section{Conclusion}\label{sec:conclusion}
\method{} and \gmethod{} exploit ULA shift structure and calibrated amplitudes for joint DOA and subarray-orientation estimation in PCAs. For uncorrelated sources, covariance coupling enables local recovery of the complete source frame beyond the strong-kernel condition. In the specified physical family of four three-sensor subarrays, generic local frame identifiability holds for $1\le K\le11$; at the eleven-source construction it coexists with continuous ambiguity under individual column constraints. The joint factor and frame perturbation analysis quantifies the source-sampling contribution to unrefined \gmethod{} angular uncertainty. Complete initialization enables refinement to attain the matched Gaussian information bound under the stated local conditions. In the five-subarray SNR experiment, unrefined \gmethod{} yielded a lower DOA RMSE at low SNR, whereas \method{} was more accurate at high SNR. The RMSEs of both refined estimators approached the CRLB at moderate and high SNRs.

\section*{Acknowledgment}
The authors used ChatGPT (OpenAI) to assist in drafting and revising Section~I, editing the language of the manuscript, refining Fig.~1, checking mathematical derivations, and reviewing the manuscript for clarity and consistency. The authors take full responsibility for the final content of the manuscript.

\begin{IEEEbiography}[{\includegraphics[width=1in,height=1.25in,clip,keepaspectratio]{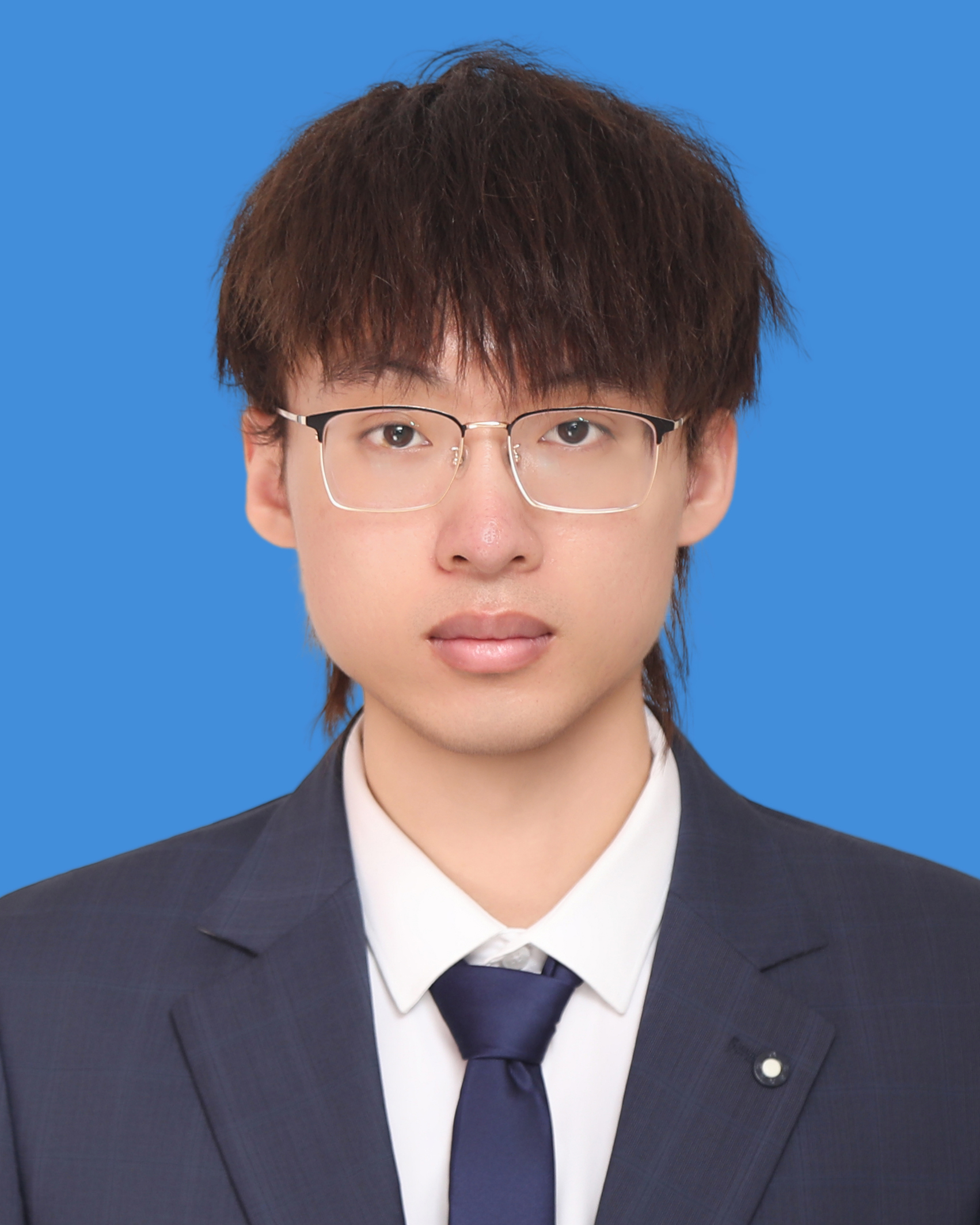}}]{Jialang Li}(Student Member, IEEE) was born in Daqing, China, in 2000. He received B.E. degree in electrical information engineering from Harbin Engineering University, Harbin, China, in 2023. He is currently working toward the Ph.D. degree in  information and communication engineering with the College of Information and Communication Engineering, Harbin Engineering University, Harbin, China.\par
His research interests include direction of arrival estimation, manifold optimization, convex optimization, and compressive sensing.
\end{IEEEbiography}
\begin{IEEEbiography}[{\includegraphics[width=1in,height=1.25in,clip,keepaspectratio]{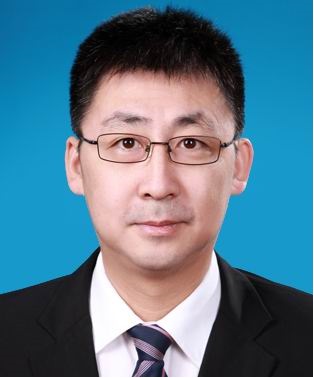}}]{Lutao Liu}(Senior Member, IEEE) was born in Harbin, China, in 1977. He received the B.A. degree in electrical engineering from Southeast University of China, Nanjing, China, in 2000, the M.Sc. degree in telecommunication engineering from the Harbin Institute of Technology, Harbin, in 2003, the M.Sc. degree in microelectronics from the Delft University of Technology, Delft, The Netherlands, in 2005, and the Ph.D. degree in telecommunication engineering from Harbin Engineering University, Harbin, in 2011.\par He was a Visiting Scholar with Signal Processing and Communication (SPAC) Laboratory, Stevens Institute of Technology, Hoboken, NJ, USA, in 2013. He is currently an Associate Professor with the College of Information and Telecommunication, Harbin Engineering University. His research interests include the general area of signal processing for telecommunication\end{IEEEbiography}

\begin{IEEEbiography}[{\includegraphics[width=1in,height=1.25in,clip,keepaspectratio]{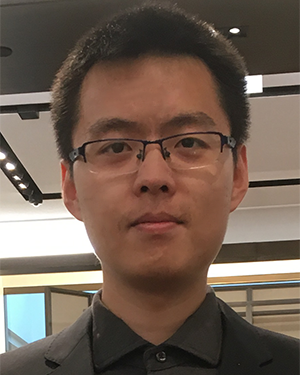}}]{Muran Guo}(Member, IEEE) received his Ph.D. from Harbin Engineering University in 2019. From October 2016 to April 2018, he was a visiting student at the Advanced Signal Processing Laboratory in Temple University, USA. He is currently an Associate Professor at the College of Information and Communication Engineering, Harbin Engineering University. His primary research interests include array signal processing, compressed sensing, and wideband signal detection and recognition. He was the Session chair of Chinese Conference on Information Fusion in 2025 and ICSPS 2025.
\end{IEEEbiography}

\clearpage
\pagenumbering{arabic}
\setcounter{section}{0}
\setcounter{subsection}{0}
\setcounter{subsubsection}{0}
\setcounter{footnote}{0}
\title{Supplementary Material: \methodname{} for Joint DOA and Subarray Orientation Estimation in Partly Calibrated Arrays}
\author{Jialang Li,~\IEEEmembership{Student Member,~IEEE,} Lutao Liu,~\IEEEmembership{Senior Member,~IEEE,}  Muran Guo,~\IEEEmembership{Member,~IEEE}}
\maketitle
This supplement contains the recovery proofs (Section~\ref{sec:supp-recovery}), covariance-to-geometry derivative, source-sampling moments, and refinement analysis (Section~\ref{app:statistical-derivations}), and numerical implementation (Section~\ref{sec:supp-implementation}). Section~\ref{sec:supp-covariance-to-geometry} gives the detailed derivative construction supporting Section V-A of the main text. Experimental configurations, benchmark implementations, and output-reporting conventions are given in Section VI of the main text. Equation numbers continue those in the manuscript; references to its results use their main-text numbers.

\section{Recovery Proofs}\label{sec:supp-recovery}
We use the main-text notation and its uncorrelated-source model. In particular, $\bm{C}=\bm{B}\bm{P}^{1/2}$, $\bm{T}_r=\bm{C}^{\mathsf H}\bm{\Xi}_r\bm{C}$, and $\mathfrak m_K$ is the real space of zero-diagonal skew-Hermitian $K\times K$ matrices. Its tangent map is $\mathcal J(\bm{\Omega})=\operatorname{stack}_r\operatorname{diag}(\bm{T}_r\bm{\Omega}-\bm{\Omega} \bm{T}_r)$. The estimation model allows free nonreference phases. The physical construction below uses the translation submodel $b_{jm,k}=\exp\{-\mathrm i\pi[m\sin(\theta_k-\alpha_j)+t_j\sin\theta_k]\}$, with $\alpha_1=t_1=0$.

\subsection{An Exact Physical Construction}\label{sec:supp-physical-construction}
For four three-element subarrays, take $\bm{t}=(0,17,39,68)$, zero orientations, unit powers, and $K=11$. Set $\sin\theta_k=a_k/128$, where
\begin{equation}\label{eq:supp-witness-integers}
\begin{split}
 \bm{a}={}&(-97,-79,-61,-43,-22,-3,\\
 &\qquad 19,37,58,77,99).
\end{split}
\end{equation}
With $\zeta=e^{2\pi\mathrm i/256}$, the steering entries are $b_{jm,k}=\zeta^{-(t_j+m)a_k}$. All required algebraic entries belong to $\mathbb Z[\zeta,1/2]$, including $\mathrm i=\zeta^{64}$. Since $282^{128}=-1\pmod{65537}$, substitution $\zeta\mapsto282$ defines a ring homomorphism into $\mathbb F_{65537}$. Conjugation is evaluated as $\zeta\mapsto\zeta^{-1}$ before substitution. A nonzero reduced determinant proves that its characteristic-zero counterpart is nonzero.

The following index conventions make the computation reproducible. Only in this construction, indices start at zero. In each three-sensor block, order constraints as $|u_1|^2-|u_0|^2$, $|u_2|^2-|u_1|^2$, and the real and imaginary parts of $u_1\overline u_2-u_0\overline u_1$. Append the three first-sensor magnitude differences relative to block one. Order pairs $a<b$ lexicographically. Omit the nonzero $\sqrt2$ weights from the orthonormal Hermitian coordinates. The corresponding structural row has entries $(\Re T_{r,ab},\Im T_{r,ab})$ for each pair. Use $(\Re\Omega_{ab},\Im\Omega_{ab})$ as tangent coordinates. Their Jacobian entries are $-2(\Re T_{r,ab},\Im T_{r,ab})$ at source-output row $a$, the opposite at row $b$, and zero otherwise.

The steering minor using the first eleven sensors has determinant $49232$ modulo $65537$. The structural minor using all nineteen rows and coordinate columns $\{0,\ldots,14,20,21,22,23\}$ has determinant $58993$. Index Jacobian rows by $11r+a$. The minor using all $110$ tangent columns and the following rows in increasing order has determinant $45639$:
\begin{equation}\label{eq:supp-witness-rows}
\begin{split}
 \mathcal I={}&[0{:}9]\cup[11{:}20]\\
 &\cup\{22,23,24,26,28,30,32,36,38\}\\
 &\cup[44{:}53]\cup[55{:}64]\cup[66{:}72]\cup[88{:}97]\\
 &\cup[99{:}108]\cup[110{:}114]\cup[132{:}141]\\
 &\cup[143{:}152]\cup[176{:}181]\cup[187{:}189],
\end{split}
\end{equation}
where $[a{:}b]$ denotes every integer from $a$ to $b$. Thus the steering, structural, and frame-Jacobian ranks are $11$, $19$, and $110$, respectively.

To obtain every smaller source count, restrict each $\bm{T}_r$ to a source subset. Zero-padding a tangent perturbation of that subset makes all omitted-source Jacobian outputs zero and preserves the retained outputs. A null perturbation would therefore be null for the eleven-source map and must vanish. Changing to positive powers scales the two tangent columns of pair $(a,b)$ by $\sqrt{p_ap_b}$ and preserves injectivity. Each source count consequently has a nonzero real analytic minor at the same translations. Its zero set has empty interior and measure zero on a connected open parameter domain containing the construction. The same reasoning applies to the steering minor and to jointly varying translations. Finally, $19<K(K-1)$ for $K\ge5$, proving the claimed separation from strong-kernel recovery.

\subsection{Ambiguity of Individual Columns}\label{sec:supp-ray-ambiguity}
At the eleven-source construction, an individual source ray belongs to $\mathbb{CP}^{10}$, which has real dimension $20$. Near a nonzero true three-sensor block, the rank-one shift constraints are equivalent to two equal-magnitude equations and
\begin{equation}\label{eq:supp-ray-phase}
 \arg u_2-2\arg u_1+\arg u_0=0
\end{equation}
on continuous local phase branches. Four blocks and three cross-block amplitude conditions give fifteen smooth equations. Their differential kernel agrees with that of the nineteen quadratic constraints. At source coordinate $\bm{e}_k$, write $\delta q_k=0$; their differential acts as $2\Re\sum_{j\ne k}(\bm{T}_r)_{kj}\delta q_j$.

Using constraint rows $\bigcup_{h=0}^4[4h{:}4h+2]$, order $j\ne k$ increasingly and then use real and imaginary tangent coordinates. The first fifteen columns give eleven nonzero minors with modular determinants
\begin{equation}\label{eq:supp-ray-minors}
\begin{split}
 &50321,3483,15671,2321,23521,35127,\\
 &3496,1508,6255,51479,48306.
\end{split}
\end{equation}
The implicit function theorem gives a five-dimensional local family around each ray. These independently varied rays satisfy the shift and amplitude constraints; no common orientation constraint is imposed on them. Their ambiguity coexists with the locally isolated complete covariance-compatible frame.

\subsection{Covariance Regularity and Local Sensitivity}\label{sec:supp-covariance-stability}
\subsubsection{Covariance regularity}\label{sec:supp-covariance-regularity}
Suppose a complete parameter perturbation gives $\delta \bm{R}=\delta \bm{C} \bm{C}^{\mathsf H}+\bm{C}\delta \bm{C}^{\mathsf H}+\delta\nu \bm{I}=0$. With $\bm{P}_n$ the projector orthogonal to $\operatorname{range}\bm{C}$, its noise block gives $\delta\nu \bm{P}_n=0$. Since $K<M$, $\delta\nu=0$. The cross block gives $\bm{P}_n\delta \bm{C}=0$, hence $\delta \bm{C}=\bm{C}\bm{\Omega}$. A left inverse of $\bm{C}$ then gives $\bm{\Omega}+\bm{\Omega}^{\mathsf H}=0$. Differentiating the column constraints yields $\mathcal J(\operatorname{off}\bm{\Omega})=0$, so frame regularity removes the off-diagonal part. Each reference first-sensor coefficient is $\sqrt{p_k}>0$. Its real differential can equal $\mathrm i\omega_k\sqrt{p_k}$ only when $\delta p_k=\omega_k=0$. Thus $\delta \bm{C}=0$. Reference adjacent-sensor ratios give $\delta\theta_k=0$; the other blocks' first-sensor phases and adjacent-sensor ratios then give $\delta\phi_{jk}=\delta\alpha_j=0$. The Gaussian information quadratic form is $\|\bm{R}^{-1/2}\delta \bm{R} \bm{R}^{-1/2}\|_F^2$, so it is positive for every nonzero parameter direction.

\subsubsection{Local frame sensitivity}\label{sec:supp-local-sensitivity}
For the stability statement, the perturbed phase-fixed residual has local expansion
\begin{equation}\label{eq:supp-local-residual}
 \widehat{\bm{f}}(\bm{u})=\bm{e}+\bm{J}_{\rm fr}\bm{u}
               +O(\|\bm{u}\|^2+\varepsilon\|\bm{u}\|),\qquad \bm{e}=O(\varepsilon).
\end{equation}
The gradient equation for its squared norm has invertible derivative $2\bm{J}_{\rm fr}^{\mathsf T}\bm{J}_{\rm fr}$ at the truth. The implicit function theorem therefore gives the main-text response and its bound using $\|\bm{J}_{\rm fr}^\dagger\|=1/\sigma_{\min}(\bm{J}_{\rm fr})$. Every Jacobian diagonal block sums to zero, so diagonal centering does not change that response.

\section{Statistical Derivations}\label{app:statistical-derivations}
Assume the main-text local regularity conditions and independent proper complex Gaussian snapshots under the diagonal-source, free-phase covariance model. All derivatives below are evaluated at the truth, with fixed dimensions, $p_k,\nu>0$, and locally inactive spectral floors and parameter clipping.

\subsection{Covariance-to-Geometry Response}\label{sec:supp-covariance-to-geometry}
\label{app:covariance-to-geometry}
This subsection derives the differential used in Section V-A of the main text under its local assumptions. Throughout, $\bm{E}\in\mathbb H_M$ is an arbitrary covariance perturbation; all quantities without hats are evaluated at the truth.

\subsubsection{Covariance-factor derivative}\label{app:factor-derivative}
Set $\bm{S}_c=\bm{C}\bm{C}^{\mathsf H}$, $\bm{G}_C=\bm{C}^{\mathsf H}\bm{C}$, $\bm{P}_s=\bm{C}\bm{G}_C^{-1}\bm{C}^{\mathsf H}$, and $\bm{P}_n=\bm{I}_M-\bm{P}_s$. The separated signal and noise spectral clusters give
\begin{align}
 \dot\nu[\bm{E}]&=\operatorname{tr}(\bm{P}_n\bm{E})/(M-K),
 \label{eq:app-noise-derivative}\\
 \dot{\bm{S}}_c[\bm{E}]&=\bm{E}-\bm{P}_n\bm{E}\bm{P}_n-\dot\nu[\bm{E}]\bm{P}_s.
 \label{eq:app-signal-derivative}
\end{align}
The first identity differentiates the mean of the noise eigenvalues. For the second, the projector derivative is $\dot{\bm{P}}_s=\bm{P}_n\bm{E}\bm{S}_c^\dagger+\bm{S}_c^\dagger\bm{E}\bm{P}_n$. Substitution in $\bm{P}_s(\bm{R}-\nu\bm{I})\bm{P}_s$ yields~\eqref{eq:app-signal-derivative}.

Let $\bm{\Delta}_W=\mathcal L_W[\bm{E}]$ be the derivative of the factor aligned by $\bm{C}^{\mathsf H}\widehat{\bm{W}}_{\rm al}\succ0$. Differentiating its covariance identity gives
\[
 \dot{\bm{S}}_c[\bm{E}]
 =\bm{\Delta}_W\bm{C}^{\mathsf H}+\bm{C}\bm{\Delta}_W^{\mathsf H},
\]
while the alignment makes $\bm{A}_E=\bm{C}^{\mathsf H}\bm{\Delta}_W$ Hermitian. Multiplying this identity by $\bm{P}_n$ on the left and $\bm{C}\bm{G}_C^{-1}$ on the right gives $\bm{P}_n\bm{\Delta}_W=\bm{P}_n\bm{E}\bm{C}\bm{G}_C^{-1}$. The complementary component is $\bm{P}_s\bm{\Delta}_W=\bm{C}\bm{G}_C^{-1}\bm{A}_E$. Hence
\begin{equation}\label{eq:frontend-factor-response}
 \mathcal L_W[\bm{E}]=\bm{P}_n\bm{E}\bm{C}\bm{G}_C^{-1}
                    +\bm{C}\bm{G}_C^{-1}\bm{A}_E.
\end{equation}
Multiplication of the same identity by $\bm{C}^{\mathsf H}$ and $\bm{C}$ gives the signal-block equation
\begin{equation}\label{eq:frontend-factor-sylvester}
 \bm{G}_C\bm{A}_E+\bm{A}_E\bm{G}_C
 =\bm{C}^{\mathsf H}\bm{E}\bm{C}-\dot\nu[\bm{E}]\bm{G}_C.
\end{equation}
Since $\bm{G}_C\succ0$, this Sylvester equation has a unique Hermitian solution. Thus the aligned factor is differentiable even when positive signal eigenvalues coincide; only their separation from the noise cluster is needed.

\subsubsection{Coupled frame response}\label{app:frame-derivative}
Use an orthonormal real basis of the zero-diagonal skew-Hermitian tangent space and write $\bm{\Omega}(\bm{u})=\sum_\ell u_\ell\bm{\Omega}_\ell$. Expanding the centered structural residual at the aligned factor and the identity frame gives
\[
 \bm{e}[\bm{E}]+\bm{J}_{\rm fr}\bm{u}
 +O(\|\bm{u}\|^2+\|\bm{E}\|\|\bm{u}\|+\|\bm{E}\|^2),
\]
where $\bm{e}[\bm{E}]$ is the factor-induced residual defined in Section V-A2 of the main text. Its first-order normal equation is $\bm{J}_{\rm fr}^{\mathsf T}(\bm{J}_{\rm fr}\bm{u}+\bm{e}[\bm{E}])=0$. Full column rank of $\bm{J}_{\rm fr}$ gives the frame response $\mathcal L_u$ stated there. Differentiating the product of the aligned factor and fitted unitary frame then gives the total column response $\mathcal L_C$ in the same subsection. A change of factor alignment adds a tangent rotation to the first term and subtracts it from the second, leaving the recovered-column response unchanged up to column phases.

\subsubsection{Physical-fit derivative}\label{app:physical-derivative}
For $\bm{c}_k=\bm{C}_{:,k}$ and $\bm{n}_k=\bm{c}_k/\|\bm{c}_k\|$, a recovered-column perturbation $\bm{\Delta}_C$ induces
\begin{equation}\label{eq:frontend-normalization}
 \dot{\bm{n}}_k[\bm{\Delta}_C]=
 \frac{(\bm{\Delta}_C)_k-\bm{n}_k\operatorname{Re}\{\bm{n}_k^{\mathsf H}(\bm{\Delta}_C)_k\}}
      {\|\bm{c}_k\|}.
\end{equation}
Here $\dot{\bm{n}}_{jk}[\bm{\Delta}_C]$ denotes the $j$th subarray block of $\dot{\bm{n}}_k[\bm{\Delta}_C]$. Consider the local least-squares fit with block phases and a common real column amplitude before their analytical elimination. Use the real inner product $\operatorname{Re}(\bm{x}^{\mathsf H}\bm{y})$. For $\beta_{jk}=\theta_k-\alpha_j$, the raw angular derivative is $-\mathrm i\pi m\cos\beta_{jk}\,n_{jm,k}$, and the block phase direction is $\mathrm i\bm{n}_{jk}$. Since $|n_{jm,k}|^2=1/M$ at the truth, orthogonal projection away from this phase direction subtracts the mean sensor index:
\begin{equation}\label{eq:frontend-projected-tangent}
 d_{jm,k}^{\rm ang}
 =-\mathrm i\pi\left(m-\frac{M_j-1}{2}\right)
       \cos\beta_{jk}\,n_{jm,k}.
\end{equation}
The projected tangent is also orthogonal to the common real amplitude direction, so eliminating that amplitude adds no geometric cross term. Its squared norm is
\begin{equation}\label{eq:frontend-angle-weights}
 w_{jk}=\|\bm{d}_{jk}^{\rm ang}\|^2
 =\frac{\pi^2\cos^2\beta_{jk}}{M}\,
       \frac{M_j(M_j^2-1)}{12}.
\end{equation}

Define $t_{jk}[\bm{\Delta}_C]=\operatorname{Re}\{(\bm{d}_{jk}^{\rm ang})^{\mathsf H}\dot{\bm{n}}_{jk}[\bm{\Delta}_C]\}$, and stack $(j,k)$ by subarray and then source. Let $\bm{D}_g$ map geometry perturbations to local-angle perturbations: row $(j,k)$ has coefficient $1$ on $\theta_k$ and $-1$ on $\alpha_j$ for $j\ge2$. The projected physical-fit normal equations are
\[
 \bm{D}_g^{\mathsf T}\operatorname{Diag}(\bm{w})\bm{D}_g\,\delta\bm{g}
 =\bm{D}_g^{\mathsf T}\bm{t}[\bm{\Delta}_C].
\]
Here $w_{jk}>0$ because $M_j\ge2$ and $\cos\beta_{jk}\ne0$. The reference rows with $\alpha_1=0$ determine all $\delta\theta_k$, and the remaining rows determine the $\delta\alpha_j$. Thus $\bm{D}_g$ has full column rank and the weighted Gram matrix is positive definite. Substituting the total perturbation $\bm{\Delta}_C=\mathcal L_C[\bm{E}]$ gives the explicit geometry response stated in Section V-A3 of the main text.
The factor, frame, and physical-fit maps are smooth on the stated local branches. Their composition has derivative $\mathcal L_g$, and applying it to $\bm{E}_a^{(M)}$ gives column $a$ of $\bm{L}_g$. The resulting first-order expansion is $\bm{g}_0-\bm{g}_\star=\bm{L}_g\operatorname{hvec}_M(\widehat{\bm{R}}-\bm{R})+o_p(T^{-1/2})$, including the assumed local numerical errors. This completes the derivative construction used in Theorem 6 of the main text.

\subsection{Source-Sampling Moments}\label{sec:supp-source-moments}
This subsection derives the covariance components in Section V-B of the main text. Abbreviate the Frobenius-orthonormal Hermitian basis matrices as $\bm{E}_a=\bm{E}_a^{(M)}$ and put $\bm{S}_c=\bm{C}\bm{C}^{\mathsf H}$. For a standard proper complex Gaussian vector $\bm{x}$ and Hermitian test matrices $\bm{U},\bm{V}$, the centered quadratic moments satisfy
\begin{equation}\label{eq:stat-quadratic-moment}
 \mathbb E\bigl[(\bm{x}^{\mathsf H}\bm{U}\bm{x}-\operatorname{tr}\bm{U})
 (\bm{x}^{\mathsf H}\bm{V}\bm{x}-\operatorname{tr}\bm{V})\bigr]
 =\operatorname{Re}\operatorname{tr}(\bm{U}\bm{V}).
\end{equation}
This follows from $\mathbb E[\overline x_i x_j\overline x_k x_l]=\delta_{ij}\delta_{kl}+\delta_{il}\delta_{kj}$. For the source term, take $\bm{x}=\bm{z}$ and $\bm{U}=\bm{A}_a^{ss}$, $\bm{V}=\bm{A}_b^{ss}$, where $\bm{A}_a^{ss}=\bm{C}^{\mathsf H}\bm{E}_a\bm{C}$. Cyclicity of the trace gives the source covariance stated in Section V-B. For the noise term, take $\bm{x}=\bm{n}$, $\bm{U}=\bm{E}_a$, and $\bm{V}=\bm{E}_b$; Frobenius orthonormality gives the identity covariance.

For the signal--noise term, define $r_a=\bm{n}^{\mathsf H}\bm{E}_a\bm{C}\bm{z}$. Its Hermitian coordinate is $[\operatorname{hvec}_M(\bm{E}_{sn})]_a=r_a+\overline r_a$. Independence and properness yield
\begin{equation}\label{eq:stat-mixed-moments}
 \mathbb E[r_a r_b]=0,\qquad
 \mathbb E[r_a\overline r_b]=\operatorname{tr}(\bm{E}_a\bm{S}_c\bm{E}_b).
\end{equation}
Consequently,
\begin{equation}\label{eq:stat-mixed-covariance}
 (\bm{V}_{sn})_{ab}=2\operatorname{Re}\operatorname{tr}(\bm{E}_a\bm{S}_c\bm{E}_b).
\end{equation}
This equals the main-text trace expression because $\operatorname{tr}(\bm{E}_a\bm{E}_b\bm{S}_c)$ is the complex conjugate of $\operatorname{tr}(\bm{E}_a\bm{S}_c\bm{E}_b)$. The source and noise quadratic terms are independent and centered. Conditional on either $\bm{z}$ or $\bm{n}$, the signal--noise term has zero mean, so its covariance with the corresponding quadratic term vanishes. These facts establish the covariance decomposition used in Section V-B.

\subsection{Complete Initialization}\label{sec:supp-complete-initialization}
The local physical fit provides root-$T$ geometry and relative phases; the noise-variance derivative~\eqref{eq:app-noise-derivative} provides the noise rate. For general positive powers, a complete initializer can use
\begin{equation}\label{eq:stat-power-initializer}
 \widehat p_{0k}^{\rm gen}=
 [\widehat{\bm{B}}_0^\dagger(\widehat{\bm{R}}-\widehat\nu_0\bm{I})
                         \widehat{\bm{B}}_0^{\dagger\mathsf H}]_{kk},
\end{equation}
with locally inactive positivity protection. At the population model this expression equals $p_k$; smoothness of the full-rank pseudoinverse proves its root-$T$ rate. Thus $\eta_{0k}=\log(\widehat p_{0k}^{\rm gen}/\widehat\nu_0)$ completes $\bm{x}_0$ at that rate.

For equal true powers $p$, the energy estimate $(\operatorname{tr}\widehat{\bm{R}}-M\widehat\nu_0)/(MK)$ equals $p$ at the population model and is root-$T$ consistent. Its experimental floor preserves this rate when $p\ge\nu/10$, including equality by Lipschitz continuity; log clipping must be inactive. At unequal powers the common energy seed estimates their average and does not generally satisfy the complete-rate condition.

\subsection{Refinement Efficiency}\label{sec:supp-refinement-efficiency}
\subsubsection{One-step update}\label{sec:supp-one-step}
For $\bm{x}=(\bm{g},\bm{\varphi},\bm{\eta})$, write $\bm{Z}_x=\bm{B}(\bm{x})\operatorname{Diag}(e^{\bm{\eta}/2})$ and $\bm{A}=\bm{I}+\bm{Z}_x\bm{Z}_x^{\mathsf H}$. Profiling $\bm{R}=\nu \bm{A}$ gives
\begin{equation}\label{eq:stat-profile-likelihood}
 F_c(\bm{x})=\log\det \bm{A}+M\log\widehat\nu(\bm{x}).
\end{equation}
Here $\widehat\nu(\bm{x})=\operatorname{tr}(\bm{A}^{-1}\widehat{\bm{R}})/M$ is the profiled noise scale. Let $\bm{A}_a=\partial \bm{A}/\partial x_a$, $\kappa_a=\operatorname{tr}(\bm{A}^{-1}\bm{A}_a)$, and $F_{ab}=\Re\operatorname{tr}(\bm{A}^{-1}\bm{A}_a\bm{A}^{-1}\bm{A}_b)$. The joint per-snapshot information for $(\bm{x},\log\nu)$ has blocks $\bm{F}$, $\bm{\kappa}$, and $M$. Eliminating the scale gives
\begin{equation}\label{eq:stat-efficient-fisher}
 \bm{\mathcal F}=\bm{F}-M^{-1}\bm{\kappa}\bm{\kappa}^{\mathsf T}.
\end{equation}
This expected information need not equal the finite-sample Hessian.

At the truth define $\bm{K}_a^{\rm sc}=\bm{A}_\star^{-1/2}\bm{A}_a\bm{A}_\star^{-1/2}-(\kappa_a/M)\bm{I}$ and $\bm{\xi}_t=\bm{A}_\star^{-1/2}\bm{y}_t/\sqrt{\nu_\star}$. The efficient score $s_a(\bm{\xi}_t)=\bm{\xi}_t^{\mathsf H}\bm{K}_a^{\rm sc}\bm{\xi}_t$ has zero mean and covariance $\mathcal F_{\star,ab}$. Put $\overline{\bm{s}}_T=T^{-1}\sum_t \bm{s}(\bm{\xi}_t)$. Profiling and Taylor expansion at a root-$T$ initializer give
\begin{equation}\label{eq:stat-score-expansion}
 \nabla F_c(\bm{x}_0)=-\overline{\bm{s}}_T+
       \bm{\mathcal F}_\star(\bm{x}_0-\bm{x}_\star)+o_p(T^{-1/2}).
\end{equation}
Since $\bm{\mathcal F}(\bm{x}_0)=\bm{\mathcal F}_\star+o_p(1)$, the full update
\begin{equation}\label{eq:stat-one-step}
 \bm{x}_1=\bm{x}_0-\bm{\mathcal F}(\bm{x}_0)^{-1}\nabla F_c(\bm{x}_0)
\end{equation}
has error $\bm{\mathcal F}_\star^{-1}\overline{\bm{s}}_T+o_p(T^{-1/2})$. The score CLT proves the one-step claim, allowing an initializer based on the same observations.

\subsubsection{Iterative output}\label{sec:supp-iterative-output}\label{cor:stat-iterative-efficiency}
For a consistent interior output $\widehat{\bm{x}}$, integrate the sample Hessian along the segment from $\bm{x}_\star$ to $\widehat{\bm{x}}$. Smooth dependence on $\widehat{\bm{R}}$ and consistency imply $\overline{\bm{H}}_T=\bm{\mathcal F}_\star+o_p(1)$. At the truth, $\nabla F_c(\bm{x}_\star)=-\overline{\bm{s}}_T+O_p(T^{-1})$. Therefore
\begin{equation}\label{eq:stat-integrated-gradient}
 \nabla F_c(\widehat{\bm{x}})=
 -\overline{\bm{s}}_T+\overline{\bm{H}}_T(\widehat{\bm{x}}-\bm{x}_\star)+O_p(T^{-1}).
\end{equation}
A true gradient residual $o_p(T^{-1/2})$ gives the same efficient expansion and first establishes the root-$T$ rate. A numerical stopping residual suffices only if its gradient evaluation error is also below that scale.

Finally, taking the geometry block of $\bm{\mathcal F}_\star^{-1}/T$ eliminates the remaining phase and power nuisances. This gives the free-phase matched CRB used in the figures, including when the generating phases happen to satisfy shared physical translations.

\section{Numerical Implementation}\label{sec:supp-implementation}
This section records the implementation used for the Monte Carlo results. R1-STAR and G-R1-STAR share the physical fit and covariance-likelihood refinement.

\subsection{Structural Recovery}\label{sec:supp-structural-recovery}
The thin SVD of $\bm{Y}$ gives $\widehat{\bm{U}}_s$ and $\widehat\lambda_i=s_i^2/T$. Set $s_T=\|\bm{Y}\|_F^2/(MT)$ and $\nu_{\min}=\max(10^{-12}s_T,\mathrm{realmin})$, where $\mathrm{realmin}$ is the smallest positive normal floating-point value. Estimate the noise level from the mean of all $M-K$ trailing covariance eigenvalues, including zeros for $T<M$, with lower bound $\nu_{\min}$. Apply the same floor to each $\widehat\lambda_k-\widehat\nu_0$ when forming the covariance factor.

Use Frobenius-orthonormal Hermitian coordinates, including the $\sqrt2$ off-diagonal weights. If $\bm{E}_j^+$ and $\bm{E}_j^-$ select the last and first $M_j-1$ sensors in block $j$, its ambient forms are $(\bm{E}_j^+)^{\mathsf H}\bm{E}_\ell^{(M_j-1)}\bm{E}_j^+-(\bm{E}_j^-)^{\mathsf H}\bm{E}_\ell^{(M_j-1)}\bm{E}_j^-$. Append $\bm{e}_{j0}\bm{e}_{j0}^{\mathsf H}-\bm{e}_{10}\bm{e}_{10}^{\mathsf H}$ for $j\ge2$, where $\bm{e}_{j0}$ selects the first sensor of block $j$. This specifies all $r_0$ forms $\bm{\Xi}_r$ without unknown physical parameters.

For R1-STAR, retain the complete right singular-vector basis of $\widehat{\bm{D}}$, including null directions of wide matrices, and take the $K$ smallest directions. Starting from $\bm{I}_K$, perform 100 alternating projections between their Hermitian span with trace $K$ and the cone with eigenvalues at least $10^{-4}$. A squared trace-direction norm below $10^{-14}$ is a failure. Cholesky-factor the resulting positive metric and whiten the $K$ approximate kernel forms. Finite projection budgets are an approximation to simultaneous metric feasibility.

Both JD and JZD start from $\bm{Q}=\bm{I}_K$ and visit pairs $a<b$ in lexicographic order. At a pair, write $\widetilde{\bm{T}}_r=\bm{Q}^{\mathsf H}\bm{H}_r\bm{Q}$ and $\delta_r=(\widetilde T_{r,aa}-\widetilde T_{r,bb})/2$. Form
\begin{equation}\label{eq:impl-pair-vector}
 \bm{v}_r=\left(\operatorname{Re}\widetilde T_{r,ab},-\operatorname{Im}\widetilde T_{r,ab},\delta_r\right)^{\mathsf T}.
\end{equation}
Choose a unit eigenvector $\bm{n}$ of $\sum_r\bm{v}_r\bm{v}_r^{\mathsf T}$ for its largest eigenvalue in JD or its smallest eigenvalue in JZD. Choose its sign with $n_3\ge0$. With $c=\sqrt{(1+n_3)/2}$ and $s=(n_1+\mathrm i n_2)/\sqrt{2(1+n_3)}$, right-multiply the selected columns by
\begin{equation}\label{eq:impl-pair-unitary}
 \bm{U}_{ab}=\begin{pmatrix}c&-\overline s\\s&c\end{pmatrix}.
\end{equation}
The transformed diagonal pair is $\mu_r\pm \bm{v}_r^{\mathsf T}\bm{n}$, with $\mu_r=(\widetilde T_{r,aa}+\widetilde T_{r,bb})/2$. Thus the eigenvector gives an exact two-column update. Skip it when $n_3>1-10^{-13}$. JD uses at most 40 sweeps and stops when its normalized off-diagonal residual is below $10^{-10}$, or, from sweep three onward, its change is below $10^{-10}\max(1,F_{\rm old})$. JZD uses 100 sweeps without a residual stopping test. Its uncentered and centered objectives differ only by the trace constant. For $K=1$, the unitary stage is unnecessary.

\subsection{Physical Projection and BFGS}\label{sec:supp-physical-fit}
The experimental box is $\theta_k\in[-54^\circ,54^\circ]$ and $\alpha_j\in[-35^\circ,35^\circ]$ for $j\ge2$; hence every local angle lies in $[-89^\circ,89^\circ]$. Internally, angles and derivatives use radians. Clip the orientation seeds first, then the DOA seeds. The fit uses $F_{\rm phys}$ without division by $K$ and evaluates the equivalent sum of fitted squared residuals to avoid cancellation.

For normalized blocks $\bm{n}_{jk}$, set $h_{jk}=\bm{a}_{jk}^{\mathsf H}\bm{n}_{jk}$. Along a real direction $\bm{v}$, the steering derivative is $\dot a_{jm,k}=-\mathrm i\pi m\cos(\theta_k-\alpha_j)a_{jm,k}(v_{\theta_k}-v_{\alpha_j})$, with $v_{\alpha_1}=0$. Therefore $\dot h_{jk}=\dot{\bm{a}}_{jk}^{\mathsf H}\bm{n}_{jk}$ and
\begin{equation}\label{eq:impl-physical-derivative}
 dF_{\rm phys}[\bm{v}]= -\frac2M\sum_k\left(\sum_j|h_{jk}|\right)
 \sum_j\frac{\operatorname{Re}(\overline h_{jk}\dot h_{jk})}{|h_{jk}|}.
\end{equation}
This gradient formula holds when the fitted block correlations are nonzero. Their phases give the relative phase initializer after fitting.

Projected BFGS starts with inverse-Hessian approximation $\bm{H}_{\mathrm{B}}=\bm{I}$. Limit the largest geometric component of each proposed direction to $3^\circ$ by a common scaling. Use box projection and Armijo coefficient $10^{-4}$ with at most 25 trial factors $2^{-\ell}$, $\ell=0,\ldots,24$. For an accepted displacement $\bm{s}_{\mathrm{B}}$ and gradient change $\bm{y}_{\mathrm{B}}$, let $\rho_{\mathrm{B}}=1/(\bm{s}_{\mathrm{B}}^{\mathsf T}\bm{y}_{\mathrm{B}})$ and $\bm{V}_{\mathrm{B}}=\bm{I}-\rho_{\mathrm{B}}\bm{s}_{\mathrm{B}}\bm{y}_{\mathrm{B}}^{\mathsf T}$. The inverse-BFGS update is
\begin{equation}\label{eq:impl-bfgs}
 \bm{H}_{\mathrm{B}}^{+}=\bm{V}_{\mathrm{B}}\bm{H}_{\mathrm{B}}\bm{V}_{\mathrm{B}}^{\mathsf T}
                  +\rho_{\mathrm{B}}\bm{s}_{\mathrm{B}}\bm{s}_{\mathrm{B}}^{\mathsf T}.
\end{equation}
Apply it only when $\bm{s}_{\mathrm{B}}^{\mathsf T}\bm{y}_{\mathrm{B}}>10^{-12}\|\bm{s}_{\mathrm{B}}\|\|\bm{y}_{\mathrm{B}}\|$ and is positive; otherwise reset $\bm{H}_{\mathrm{B}}=\bm{I}$. Stop after 60 updates, when the projected-gradient infinity norm is below $10^{-9}$, or when the accepted displacement infinity norm is below $10^{-9}$ rad. If no step is accepted, retain the last accepted fit. No truth-based restart is used.

The refinement seed sorts the fitted DOAs and applies the same permutation to the phase columns. It uses the common power $\bar p_0=\max\{(\operatorname{tr}\widehat{\bm{R}}-M\widehat\nu_0)/(MK),\widehat\nu_0/10\}$ and $\eta_{0k}=\operatorname{clip}(\log(\bar p_0/\widehat\nu_0),-8,12)$. Subsequent powers remain distinct optimization variables.

\subsection{Low-Rank Likelihood and Fisher Products}\label{sec:supp-lowrank}
For the current shape $\bm{x}$, define $\bm{Z}=\bm{Z}_x$ and $\bm{K}_x=\bm{I}_K+\bm{Z}^{\mathsf H}\bm{Z}$. Cholesky-factor $\bm{K}_x$ and compute $\bm{U}=\bm{Z}\bm{K}_x^{-1}$ by triangular solves. The inverse action is $\mathcal W(\bm{X})=\bm{X}-\bm{U}(\bm{Z}^{\mathsf H}\bm{X})=\bm{A}^{-1}\bm{X}$. With the full thin SVD $\bm{Y}=\bm{U}_Y\bm{\Sigma}_Y\bm{V}_Y^{\mathsf H}$, retain $\bm{Y}_c=\bm{U}_Y\bm{\Sigma}_Y$, so that $\bm{Y}_c\bm{Y}_c^{\mathsf H}=\bm{Y}\bm{Y}^{\mathsf H}$. Define $\bm{X}_c=\bm{U}^{\mathsf H}\bm{Y}_c$ and $\bm{E}_c=\bm{Y}_c-\bm{Z}\bm{X}_c$. Stable scale and likelihood evaluation gives
\begin{align}
 \widehat\nu(\bm{x})&=\frac{\|\bm{E}_c\|_F^2+\|\bm{X}_c\|_F^2}{MT},
 \label{eq:impl-stable-profile}\\
 F_c(\bm{x})&=\log\det \bm{K}_x+M\log\widehat\nu(\bm{x}).
 \label{eq:impl-lowrank-likelihood}
\end{align}
The divisor remains the original snapshot count $T$. Keeping only the leading $K$ singular components would change the likelihood. Define $\bm{G}_x=\bm{U}-\bm{E}_c\bm{X}_c^{\mathsf H}/(T\widehat\nu)$. Its real gradient components are
\begin{equation}\label{eq:impl-profile-gradient}
 [\nabla F_c]_a=2\operatorname{Re}\operatorname{tr}(\bm{Z}_{x,a}^{\mathsf H}\bm{G}_x),
 \qquad \bm{Z}_{x,a}=\partial \bm{Z}_x/\partial x_a.
\end{equation}
No covariance derivative tensor is stored. For a real direction $\bm{v}$, the required steering-factor derivative is
\begin{equation}\label{eq:impl-likelihood-direction}
\begin{split}
 (\dot{\bm{Z}}[\bm{v}])_{jm,k}=Z_{jm,k}\bigl[&-\mathrm i\pi m\cos(\theta_k-\alpha_j)
 (v_{\theta_k}-v_{\alpha_j})\\
 &+\mathrm i v_{\phi_{jk}}+v_{\eta_k}/2\bigr],
\end{split}
\end{equation}
where $v_{\alpha_1}=v_{\phi_{1k}}=0$.

To apply the scale-profiled Fisher matrix, put $\bm{D}_v=\mathcal W(\dot{\bm{Z}}[\bm{v}])$, $\bm{S}_K=\bm{Z}^{\mathsf H}\bm{U}$, $\bm{T}_v=\dot{\bm{Z}}[\bm{v}]^{\mathsf H}\bm{U}$, and $\kappa_v=2\operatorname{Re}\operatorname{tr}(\bm{T}_v)$. Form
\begin{equation}\label{eq:impl-fisher-direction}
 \bm{E}_v=\bm{D}_v\bm{S}_K+\bm{U}\bm{T}_v-\frac{\kappa_v}{M}\bm{U}.
\end{equation}
Then
\begin{equation}\label{eq:impl-fisher-product}
 [\bm{\mathcal F}(\bm{x})\bm{v}]_a=2\operatorname{Re}\operatorname{tr}(\bm{Z}_{x,a}^{\mathsf H}\bm{E}_v).
\end{equation}
These formulas follow by substituting $d\bm{A}=d\bm{Z}\,\bm{Z}^{\mathsf H}+\bm{Z}\,d\bm{Z}^{\mathsf H}$ in the Gaussian likelihood and information. The final term in $\bm{E}_v$ retains the noise-scale Schur complement in~\eqref{eq:stat-efficient-fisher}.

\subsection{Finite-Budget Damped Refinement}\label{sec:supp-refinement-implementation}
The diagonal scale for damping and preconditioning uses steering-derivative energies and the diagonal of $\bm{S}_K=\bm{Z}^{\mathsf H}\bm{A}^{-1}\bm{Z}$. The latter is floored at $10^{-4}$ and the scale entries at $10^{-3}$. PCG uses at most $\min(2d_x,100)$ products and relative residual tolerance $0.01$ against the gradient norm. The current $\bm{x}$ and Fisher operator stay fixed during each inner solve. A non-descent direction is replaced by the negative gradient divided by the diagonal scale.

Initialize the damping at $\mu=10^{-2}$. Common-scale the direction so that no geometric component exceeds $3^\circ$ and no free-phase or log-power component exceeds $0.5$. Project geometry onto the stated box and each $\eta_k$ onto $[-8,12]$; phases are unconstrained. Accept a finite candidate only for strict likelihood decrease, then set $\mu\leftarrow\max(\mu/2,10^{-7})$. Otherwise retain the current shape and set $\mu\leftarrow\min(5\mu,10^9)$.

The outer budget is 100 attempts, including rejected candidates. Stop if the projected-gradient infinity norm is below $10^{-8}$, if damping reaches $10^9$, or after twelve consecutive rejections. An accepted step also stops the procedure if its infinity norm is below $10^{-7}$, or if both its norm is below $10^{-5}$ and the likelihood decrease is below $10^{-10}\max(1,|F_{c,\rm old}|)$. Every finite returned estimate remains in the reported RMSE, including outputs at the iteration limit.


\begin{thebibliography}{99}
\bibitem{krim1996}
H. Krim and M. Viberg, \textquotedblleft Two decades of array signal processing research: The parametric approach,\textquotedblright{} \emph{IEEE Signal Process. Mag.}, vol. 13, no. 4, pp. 67--94, July 1996, doi: \href{https://doi.org/10.1109/79.526899}{10.1109/\allowbreak\mbox{79.526899}}.
\bibitem{pesavento2023}
M. Pesavento, M. Trinh-Hoang, and M. Viberg, \textquotedblleft Three more decades in array signal processing research: An optimization and structure exploitation perspective,\textquotedblright{} \emph{IEEE Signal Process. Mag.}, vol. 40, no. 4, pp. 92--106, June 2023, doi: \href{https://doi.org/10.1109/MSP.2023.3255558}{10.1109/\allowbreak\mbox{MSP.2023.3255558}}.
\bibitem{stoica1989}
P. Stoica and A. Nehorai, \textquotedblleft MUSIC, maximum likelihood, and Cram\'er--Rao bound,\textquotedblright{} \emph{IEEE Trans. Acoust., Speech, Signal Process.}, vol. 37, no. 5, pp. 720--741, May 1989, doi: \href{https://doi.org/10.1109/29.17564}{10.1109/\allowbreak\mbox{29.17564}}.
\bibitem{viberg1991}
M. Viberg and B. Ottersten, \textquotedblleft Sensor array processing based on subspace fitting,\textquotedblright{} \emph{IEEE Trans. Signal Process.}, vol. 39, no. 5, pp. 1110--1121, May 1991, doi: \href{https://doi.org/10.1109/78.80966}{10.1109/\allowbreak\mbox{78.80966}}.
\bibitem{malioutov2005}
D. Malioutov, M. {\c C}etin, and A. S. Willsky, \textquotedblleft A sparse signal reconstruction perspective for source localization with sensor arrays,\textquotedblright{} \emph{IEEE Trans. Signal Process.}, vol. 53, no. 8, pp. 3010--3022, Aug. 2005, doi: \href{https://doi.org/10.1109/TSP.2005.850882}{10.1109/\allowbreak\mbox{TSP.2005.850882}}.
\bibitem{stoica2011spice}
P. Stoica, P. Babu, and J. Li, \textquotedblleft SPICE: A sparse covariance-based estimation method for array processing,\textquotedblright{} \emph{IEEE Trans. Signal Process.}, vol. 59, no. 2, pp. 629--638, Feb. 2011, doi: \href{https://doi.org/10.1109/TSP.2010.2090525}{10.1109/\allowbreak\mbox{TSP.2010.2090525}}.
\bibitem{yang2015gridless}
Z. Yang and L. Xie, \textquotedblleft On gridless sparse methods for line spectral estimation from complete and incomplete data,\textquotedblright{} \emph{IEEE Trans. Signal Process.}, vol. 63, no. 12, pp. 3139--3153, June 2015, doi: \href{https://doi.org/10.1109/TSP.2015.2420541}{10.1109/\allowbreak\mbox{TSP.2015.2420541}}.
\bibitem{pesavento2002}
M. Pesavento, A. B. Gershman, and K. M. Wong, \textquotedblleft Direction finding in partly calibrated sensor arrays composed of multiple subarrays,\textquotedblright{} \emph{IEEE Trans. Signal Process.}, vol. 50, no. 9, pp. 2103--2115, Sep. 2002, doi: \href{https://doi.org/10.1109/TSP.2002.801929}{10.1109/\allowbreak\mbox{TSP.2002.801929}}.
\bibitem{see2004}
C. M. S. See and A. B. Gershman, \textquotedblleft Direction-of-arrival estimation in partly calibrated subarray-based sensor arrays,\textquotedblright{} \emph{IEEE Trans. Signal Process.}, vol. 52, no. 2, pp. 329--338, Feb. 2004, doi: \href{https://doi.org/10.1109/TSP.2003.821101}{10.1109/\allowbreak\mbox{TSP.2003.821101}}.
\bibitem{elkader2006}
S. A. Elkader, A. B. Gershman, and K. M. Wong, \textquotedblleft Rank reduction direction-of-arrival estimators with an improved robustness against subarray orientation errors,\textquotedblright{} \emph{IEEE Trans. Signal Process.}, vol. 54, no. 5, pp. 1951--1955, May 2006, doi: \href{https://doi.org/10.1109/TSP.2006.872321}{10.1109/\allowbreak\mbox{TSP.2006.872321}}.
\bibitem{schmidt1986}
R. O. Schmidt, \textquotedblleft Multiple emitter location and signal parameter estimation,\textquotedblright{} \emph{IEEE Trans. Antennas Propag.}, vol. 34, no. 3, pp. 276--280, Mar. 1986, doi: \href{https://doi.org/10.1109/TAP.1986.1143830}{10.1109/\allowbreak\mbox{TAP.1986.1143830}}.
\bibitem{ng1996}
B. C. Ng and C. M. S. See, \textquotedblleft Sensor-array calibration using a maximum-likelihood approach,\textquotedblright{} \emph{IEEE Trans. Antennas Propag.}, vol. 44, no. 6, pp. 827--835, June 1996, doi: \href{https://doi.org/10.1109/8.509886}{10.1109/\allowbreak\mbox{8.509886}}.
\bibitem{weiss1989}
A. J. Weiss and B. Friedlander, \textquotedblleft Array shape calibration using sources in unknown locations---A maximum likelihood approach,\textquotedblright{} \emph{IEEE Trans. Acoust., Speech, Signal Process.}, vol. 37, no. 12, pp. 1958--1966, Dec. 1989, doi: \href{https://doi.org/10.1109/29.45542}{10.1109/\allowbreak\mbox{29.45542}}.
\bibitem{weiss1996}
A. J. Weiss and B. Friedlander, \textquotedblleft DOA and steering vector estimation using a partially calibrated array,\textquotedblright{} \emph{IEEE Trans. Aerosp. Electron. Syst.}, vol. 32, no. 3, pp. 1047--1057, July 1996, doi: \href{https://doi.org/10.1109/7.532263}{10.1109/\allowbreak\mbox{7.532263}}.
\bibitem{liao2012}
B. Liao and S. C. Chan, \textquotedblleft Direction finding with partly calibrated uniform linear arrays,\textquotedblright{} \emph{IEEE Trans. Antennas Propag.}, vol. 60, no. 2, pp. 922--929, Feb. 2012, doi: \href{https://doi.org/10.1109/TAP.2011.2173144}{10.1109/\allowbreak\mbox{TAP.2011.2173144}}.
\bibitem{weiss2020}
A. Weiss and A. Yeredor, \textquotedblleft Asymptotically optimal blind calibration of uniform linear sensor arrays for narrowband Gaussian signals,\textquotedblright{} \emph{IEEE Trans. Signal Process.}, vol. 68, pp. 5322--5333, 2020, doi: \href{https://doi.org/10.1109/TSP.2020.3014610}{10.1109/\allowbreak\mbox{TSP.2020.3014610}}.
\bibitem{ramamohan2023}
K. N. Ramamohan, S. P. Chepuri, D. F. Comesa\~na, and G. Leus, \textquotedblleft Self-calibration of acoustic scalar and vector sensor arrays,\textquotedblright{} \emph{IEEE Trans. Signal Process.}, vol. 71, pp. 61--75, 2023, doi: \href{https://doi.org/10.1109/TSP.2022.3214383}{10.1109/\allowbreak\mbox{TSP.2022.3214383}}.
\bibitem{liu2017bss}
J. Liu, X. Wu, W. J. Emery, L. Zhang, C. Li, and K. Ma, \textquotedblleft Direction-of-arrival estimation and sensor array error calibration based on blind signal separation,\textquotedblright{} \emph{IEEE Signal Process. Lett.}, vol. 24, no. 1, pp. 7--11, Jan. 2017, doi: \href{https://doi.org/10.1109/LSP.2016.2632750}{10.1109/\allowbreak\mbox{LSP.2016.2632750}}.
\bibitem{roy1989}
R. Roy and T. Kailath, \textquotedblleft ESPRIT---Estimation of signal parameters via rotational invariance techniques,\textquotedblright{} \emph{IEEE Trans. Acoust., Speech, Signal Process.}, vol. 37, no. 7, pp. 984--995, July 1989, doi: \href{https://doi.org/10.1109/29.32276}{10.1109/\allowbreak\mbox{29.32276}}.
\bibitem{swindlehurst1992mi}
A. L. Swindlehurst, B. Ottersten, R. Roy, and T. Kailath, \textquotedblleft Multiple invariance ESPRIT,\textquotedblright{} \emph{IEEE Trans. Signal Process.}, vol. 40, no. 4, pp. 867--881, Apr. 1992, doi: \href{https://doi.org/10.1109/78.127959}{10.1109/\allowbreak\mbox{78.127959}}.
\bibitem{swindlehurst2001mi}
A. L. Swindlehurst, P. Stoica, and M. Jansson, \textquotedblleft Exploiting arrays with multiple invariances using MUSIC and MODE,\textquotedblright{} \emph{IEEE Trans. Signal Process.}, vol. 49, no. 11, pp. 2511--2521, Nov. 2001, doi: \href{https://doi.org/10.1109/78.960398}{10.1109/\allowbreak\mbox{78.960398}}.
\bibitem{pesavento2002unique}
M. Pesavento, A. B. Gershman, and K. M. Wong, \textquotedblleft On uniqueness of direction of arrival estimates using RAnk Reduction Estimator (RARE),\textquotedblright{} in \emph{Proc. IEEE Int. Conf. Acoust., Speech Signal Process. (ICASSP)}, Orlando, FL, USA, vol. 3, May 2002, pp. III-3021--III-3024, doi: \href{https://doi.org/10.1109/ICASSP.2002.5745285}{10.1109/\allowbreak\mbox{ICASSP.2002.5745285}}.
\bibitem{steffens2018}
C. Steffens and M. Pesavento, \textquotedblleft Block- and rank-sparse recovery for direction finding in partly calibrated arrays,\textquotedblright{} \emph{IEEE Trans. Signal Process.}, vol. 66, no. 2, pp. 384--399, Jan. 2018, doi: \href{https://doi.org/10.1109/TSP.2017.2770104}{10.1109/\allowbreak\mbox{TSP.2017.2770104}}.
\bibitem{song2024frare}
Q. Song, F.-G. Yan, X.-T. Meng, B.-X. Cao, and M. Jin, \textquotedblleft Fast joint DOA and inter-subarray errors estimation in partly calibrated arrays,\textquotedblright{} \emph{Radio Sci.}, vol. 59, no. 10, Art. no. e2024RS008061, Oct. 2024, doi: \href{https://doi.org/10.1029/2024RS008061}{10.1029/\allowbreak\mbox{2024RS008061}}.
\bibitem{liu2024pcra}
T. Liu, S. P. Deram, K. Ardah, M. Haardt, M. E. Pfetsch, and M. Pesavento, \textquotedblleft Gridless parameter estimation in partly calibrated rectangular arrays,\textquotedblright{} in \emph{Proc. IEEE Int. Conf. Acoust., Speech Signal Process. (ICASSP)}, Seoul, South Korea, 2024, pp. 8796--8800, doi: \href{https://doi.org/10.1109/ICASSP48485.2024.10446959}{10.1109/\allowbreak\mbox{ICASSP48485.2024.10446959}}.
\bibitem{suleiman2018}
W. Suleiman, P. Parvazi, M. Pesavento, and A. M. Zoubir, \textquotedblleft Non-coherent direction-of-arrival estimation using partly calibrated arrays,\textquotedblright{} \emph{IEEE Trans. Signal Process.}, vol. 66, no. 21, pp. 5776--5788, 2018, doi: \href{https://doi.org/10.1109/TSP.2018.2867997}{10.1109/\allowbreak\mbox{TSP.2018.2867997}}.
\bibitem{leite2024}
W. S. Leite, R. C. de Lamare, Y. Zakharov, W. Liu, and M. Haardt, \textquotedblleft Direction finding with sparse subarrays: Design, algorithms, and analysis,\textquotedblright{} \emph{IEEE Trans. Aerosp. Electron. Syst.}, vol. 60, no. 6, pp. 8149--8165, Dec. 2024, doi: \href{https://doi.org/10.1109/TAES.2024.3429474}{10.1109/\allowbreak\mbox{TAES.2024.3429474}}.
\bibitem{tirer2020}
T. Tirer and O. Bialer, \textquotedblleft A method for reducing the performance gap between non-coherent and coherent sub-arrays,\textquotedblright{} \emph{IEEE Trans. Signal Process.}, vol. 68, pp. 3358--3370, 2020, doi: \href{https://doi.org/10.1109/TSP.2020.2997196}{10.1109/\allowbreak\mbox{TSP.2020.2997196}}.
\bibitem{tirer2022}
T. Tirer and O. Bialer, \textquotedblleft Direction of arrival estimation and phase-correction for noncoherent subarrays: A convex optimization approach,\textquotedblright{} \emph{IEEE Trans. Aerosp. Electron. Syst.}, vol. 58, no. 6, pp. 5571--5585, Dec. 2022, doi: \href{https://doi.org/10.1109/TAES.2022.3175465}{10.1109/\allowbreak\mbox{TAES.2022.3175465}}.
\bibitem{zhang2023aperture}
G. Zhang, T. Huang, Y. Liu, X. Wang, and Y. C. Eldar, \textquotedblleft Direction finding in partly calibrated arrays exploiting the whole array aperture,\textquotedblright{} \emph{IEEE Trans. Aerosp. Electron. Syst.}, vol. 59, no. 5, pp. 5978--5992, Oct. 2023, doi: \href{https://doi.org/10.1109/TAES.2023.3269736}{10.1109/\allowbreak\mbox{TAES.2023.3269736}}.
\bibitem{song2026}
Q. Song, M. Jin, B.-X. Cao, F.-G. Yan, and X. Meng, \textquotedblleft An improved robustness non-coherent MUSIC against orientation errors in partly calibrated arrays,\textquotedblright{} \emph{Signal Process.}, vol. 248, Art. no. 110706, Nov. 2026, doi: \href{https://doi.org/10.1016/j.sigpro.2026.110706}{10.1016/\allowbreak\mbox{j.sigpro.2026.110706}}.
\bibitem{su2025}
Y. Su, L. Wang, Z. Hu, and Y. Liu, \textquotedblleft Direction finding in partly calibrated arrays with hybrid imperfections,\textquotedblright{} \emph{IEEE Trans. Signal Process.}, vol. 73, pp. 1979--1992, 2025, doi: \href{https://doi.org/10.1109/TSP.2025.3571836}{10.1109/\allowbreak\mbox{TSP.2025.3571836}}.
\bibitem{veen1996}
A.-J. van der Veen and A. Paulraj, \textquotedblleft An analytical constant modulus algorithm,\textquotedblright{} \emph{IEEE Trans. Signal Process.}, vol. 44, no. 5, pp. 1136--1155, 1996, doi: \href{https://doi.org/10.1109/78.502327}{10.1109/\allowbreak\mbox{78.502327}}.
\bibitem{chabriel2008}
G. Chabriel, J. Barr\`ere, N. Thirion-Moreau, and E. Moreau, \textquotedblleft Algebraic joint zero-diagonalization and blind sources separation,\textquotedblright{} \emph{IEEE Trans. Signal Process.}, vol. 56, no. 3, pp. 980--989, 2008, doi: \href{https://doi.org/10.1109/TSP.2007.908934}{10.1109/\allowbreak\mbox{TSP.2007.908934}}.
\bibitem{fadaili2007}
E. M. Fadaili, N. Thirion-Moreau, and E. Moreau, \textquotedblleft Nonorthogonal joint diagonalization/zero diagonalization for source separation based on time-frequency distributions,\textquotedblright{} \emph{IEEE Trans. Signal Process.}, vol. 55, no. 5, pp. 1673--1687, 2007, doi: \href{https://doi.org/10.1109/TSP.2006.889469}{10.1109/\allowbreak\mbox{TSP.2006.889469}}.
\bibitem{zhang2011}
W.-T. Zhang and S.-T. Lou, \textquotedblleft Iterative algorithm for joint zero diagonalization with application in blind source separation,\textquotedblright{} \emph{IEEE Trans. Neural Netw.}, vol. 22, no. 7, pp. 1107--1118, 2011, doi: \href{https://doi.org/10.1109/TNN.2011.2146275}{10.1109/\allowbreak\mbox{TNN.2011.2146275}}.
\bibitem{damm2020}
T. Damm and H. Fa{\ss}bender, \textquotedblleft Simultaneous hollowization, joint numerical range, and stabilization by noise,\textquotedblright{} \emph{SIAM J. Matrix Anal. Appl.}, vol. 41, no. 2, pp. 637--656, 2020, doi: \href{https://doi.org/10.1137/19M1294265}{10.1137/\allowbreak\mbox{19M1294265}}.
\bibitem{stoica2001crb}
P. Stoica, E. G. Larsson, and A. B. Gershman, \textquotedblleft The stochastic CRB for array processing: A textbook derivation,\textquotedblright{} \emph{IEEE Signal Process. Lett.}, vol. 8, no. 5, pp. 148--150, May 2001, doi: \href{https://doi.org/10.1109/97.917699}{10.1109/\allowbreak\mbox{97.917699}}.
\bibitem{cardoso1996}
J.-F. Cardoso and A. Souloumiac, \textquotedblleft Jacobi angles for simultaneous diagonalization,\textquotedblright{} \emph{SIAM J. Matrix Anal. Appl.}, vol. 17, no. 1, pp. 161--164, Jan. 1996, doi: \href{https://doi.org/10.1137/S0895479893259546}{10.1137/\allowbreak\mbox{S0895479893259546}}.
\bibitem{besson2013}
O. Besson and Y. I. Abramovich, \textquotedblleft On the Fisher information matrix for multivariate elliptically contoured distributions,\textquotedblright{} \emph{IEEE Signal Process. Lett.}, vol. 20, no. 11, pp. 1130--1133, 2013, doi: \href{https://doi.org/10.1109/LSP.2013.2281914}{10.1109/\allowbreak\mbox{LSP.2013.2281914}}.
\bibitem{afsari2008}
B. Afsari, \textquotedblleft Sensitivity analysis for the problem of matrix joint diagonalization,\textquotedblright{} \emph{SIAM J. Matrix Anal. Appl.}, vol. 30, no. 3, pp. 1148--1171, 2008, doi: \href{https://doi.org/10.1137/060655997}{10.1137/\allowbreak\mbox{060655997}}.
\bibitem{goodman1963}
N. R. Goodman, \textquotedblleft Statistical analysis based on a certain multivariate complex Gaussian distribution (an introduction),\textquotedblright{} \emph{Ann. Math. Statist.}, vol. 34, no. 1, pp. 152--177, 1963, doi: \href{https://doi.org/10.1214/aoms/1177704250}{10.1214/\allowbreak\mbox{aoms/1177704250}}.
\bibitem{brouste2021}
A. Brouste, C. Dutang, and D. Noutsa Mieniedou, \textquotedblleft OneStep: Le Cam's one-step estimation procedure,\textquotedblright{} \emph{The R Journal}, vol. 13, no. 1, pp. 383--394, 2021, doi: \href{https://doi.org/10.32614/RJ-2021-044}{10.32614/\allowbreak\mbox{RJ-2021-044}}.
\end{thebibliography}
\end{document}